\documentclass[sigconf,screen,nonacm]{acmart}
\usepackage{graphicx}
\usepackage[capitalize]{cleveref}
\usepackage{xspace}
\usepackage{makecell}
\usepackage{enumitem}
\usepackage{algorithm}
\usepackage[noend]{algpseudocode}
\usepackage{subcaption}
\usepackage{multirow}
\usepackage{tikz}
\usetikzlibrary{arrows.meta,calc}

\crefformat{section}{\S#2#1#3}
\Crefformat{figure}{#2Fig.~#1#3}

\setlist[enumerate]{itemsep=0.5pt,topsep=0pt,partopsep=3pt,leftmargin=*}
\setlist[itemize]{noitemsep,topsep=0pt,partopsep=3pt,leftmargin=*}

\newcommand{\sysname}{\textsc{fastGANN}\xspace}
\newcommand{\base}{\texttt{Base}\xspace}
\newcommand{\rrank}{\texttt{Q-rank}\xspace}

\newcommand{\rprune}{\texttt{Q-prune}\xspace}

\newcommand{\sift}{\texttt{sift}\xspace}
\newcommand{\deep}{\texttt{deep}\xspace}
\newcommand{\turing}{\texttt{turing}\xspace}
\newcommand{\spacev}{\texttt{spacev}\xspace}
\newcommand{\ttoi}{\texttt{t2i}\xspace}
\newcommand{\gist}{\texttt{gist}\xspace}

\newcommand{\sifth}{\texttt{sift100M}\xspace}
\newcommand{\deeph}{\texttt{deep100M}\xspace}
\newcommand{\spacevh}{\texttt{spacev100M}\xspace}
\newcommand{\turingh}{\texttt{turing100M}\xspace}
\newcommand{\ttoih}{\texttt{t2i100M}\xspace}
\newcommand{\siftb}{\texttt{sift1B}\xspace}
\newcommand{\deepb}{\texttt{deep1B}\xspace}
\newcommand{\spacevb}{\texttt{spacev1B}\xspace}
\newcommand{\turingb}{\texttt{turing1B}\xspace}
\newcommand{\ttoib}{\texttt{t2i1B}\xspace}

\newcommand{\hlt}[1]{\noindent\textbf{#1}}

\usepackage{pvldb}
\renewcommand\vldbdoi{XX.XX/XXX.XX}
\renewcommand\vldbpages{XXX-XXX}
\renewcommand\vldbavailabilityurl{https://github.com/bass-research-group/fastGANN} 

\usepackage{tikz}
\usetikzlibrary{arrows.meta,positioning,calc,fit,shapes.geometric,shadows.blur}

\newcommand{\adj}{{$\mathcal{N}$}}
\definecolor{codegreen}{rgb}{0,0.6,0}
\definecolor{codegray}{rgb}{0.5,0.5,0.5}
\definecolor{codepurple}{rgb}{0.58,0,0.82}
\definecolor{backcolour}{rgb}{0.95,0.95,0.92}
\definecolor{cerulean}{rgb}{0.0, 0.48, 0.65}

\algnewcommand\algorithmicparfor{\textbf{parallel for}}
\algnewcommand\algorithmicpardo{\textbf{do}}
\algnewcommand\algorithmicendparfor{\unskip}
\algblockdefx{ParFor}{EndParFor}[1] {\algorithmicparfor\ #1\ \algorithmicpardo} {\algorithmicendparfor}
\algtext*{EndParFor}

\author{ZeAi Sun}
\affiliation{%
  \institution{Michigan State University}
  \city{}
  \state{}
  \postcode{}
  \country{}
}
\email{sunzeai@msu.edu}

\author{Xuhao Chen}
\affiliation{
  \institution{Michigan State University}
  \streetaddress{426 Auditorium Road}
  \city{}
  \state{}
  \postcode{}
  \country{}
}
\email{cxh@msu.edu}

\date{}
\begin{document}

\title{Ultra-fast GPU Graph ANNS via Accuracy-Efficiency Co-design}

\begin{abstract}
GPUs have been used to accelerate approximate nearest neighbor search (ANNS). While recent quantized graph ANNS has made significant progress on CPU, we find that directly porting CPU-side methods to GPU is ineffective. This is because using quantized distances to rank the beam perturbs traversal paths, increases search hops, and can offset the savings from cheaper distance computation. 

We present \sysname, an accuracy- and hardware-aware GPU graph-ANNS method, to adaptively find the best accuracy-work balance and enhance GPU hardware utilization. 
\sysname adopts a hybrid-precision search strategy. It preserves exact distances for precision-critical decisions, including beam ranking and expander selection, while using quantized estimates only for error-tolerant neighbor pruning. This reduces exact vector accesses without degrading convergence speed. However, pruning alone does not fully unlock the GPU; it leaves bandwidth underutilized. We thus introduce hardware-aware speculative expansion to explore multiple beam nodes per iteration, so that the work/bandwidth saved by pruning is converted into more parallelism. 
We also introduce a bounded phase-adaptive controller that adjusts pruning online from search progress and derives the speculation degree analytically from GPU bandwidth and occupancy, avoiding manual tuning.
On an L40S GPU, across six datasets, \sysname improves QPS at 95\% recall@100 on average (geomean) by 6.5× over CAGRA, 5.2× over PathWeaver, and 4.6× over Jasper. We consistently observe significant speedups across various GPU models, graph types/degrees, recall targets, and quantizers. \sysname scales to multi-GPU and outperforms cuVS by 3.4× on four H200 GPUs at billion scale.

\end{abstract}

\maketitle


\section{Introduction}

Vector search~\cite{Milvus,Pinecone} has become a core primitive in modern data systems, powering applications such as retrieval-augmented generation (RAG), semantic search, and recommendation. Since exact search is too expensive at scale, production systems rely on approximate nearest neighbor search (ANNS), which trades a small amount of accuracy for much higher throughput. Among ANNS methods, graph indexes are widely used as they provide strong recall--latency trade-offs. GPU systems, e.g., CAGRA~\cite{CAGRA}, have thus been built to exploit massive hardware parallelism to accelerate graph-ANNS. 

However, CAGRA leaves large performance opportunities unused: recent algorithmic advances from CPU-based ANNS, such as quantized graph search in SymphonyQG~\cite{SymphonyQG}, can greatly reduce distance-computation cost. Jasper thus enhances CAGRA by incorporating CPU-side optimizations to GPU graph search. However, it can yield only modest improvement or even hurt performance. 

\begin{figure}[t]
    \includegraphics[width=\linewidth]{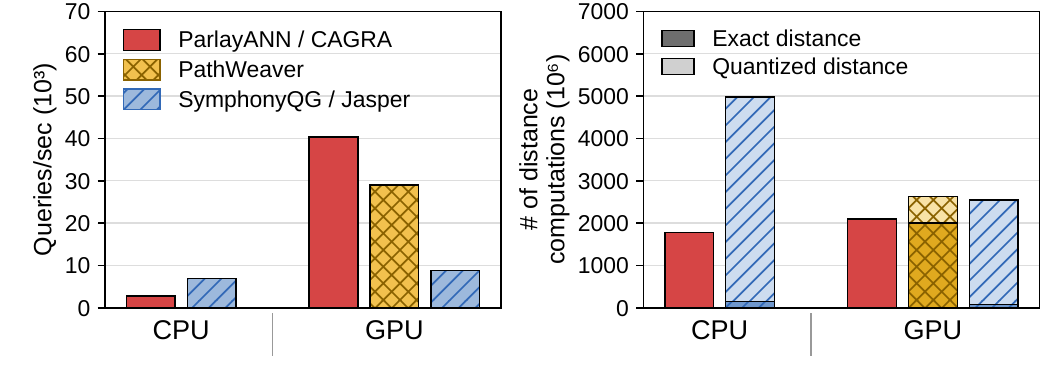}
    \vspace{-29pt}
    \caption{\small QPS (left) on {\turing at 95\% recall@100}, higher is better, and corresponding distance computation counts (right). SymphonyQG, Jasper, and PathWeaver are quantized. We parallelized SymphonyQG for fair comparison with ParlayANN on multicore. }
    \vspace{-19pt}
    \label{fig:perf-compare}
\end{figure}

\cref{fig:perf-compare} compares the throughput (left) and distance computation counts (right) of non-quantized vs. quantized methods on the CPU and GPU. Quantized search leads to a speedup on CPU but a slowdown on GPU, against non-quantized baselines. Our study in \cref{sect:inefficiency} reveals the reason: CPU and GPU graph search have fundamentally different performance bottlenecks. On CPUs, exact distance computation is often the dominant cost, so aggressively replacing exact distances with quantized estimates can produce large speedups even if the search performs more iterations. On GPUs, however, exact distance computation is already highly parallelized, while queue management, candidate merging, etc., become much more visible. As a result, the performance gain from faster estimated distance is less significant on GPUs. Meanwhile, as quantized distances are used to rank the beam, the resulting ordering errors can perturb the traversal path, increase the number of expansions (\cref{fig:distance_count_sift}), and offset the savings from cheaper distance computation.

This observation reveals a broader problem: existing optimizations for graph-ANNS treat approximate scores as a drop-in replacement for exact distances, without considering where accuracy is actually needed in the search or how the hardware differences impact the accuracy-work tradeoff. For example, Jasper~\cite{Jasper} uses quantized estimates to rank the beam. This is effective on CPUs, but on GPUs the reduced per-distance cost may not compensate for the slower convergence caused by approximate beam ordering. PathWeaver~\cite{PathWeaver} uses a lightweight score to prune candidates, requiring a manual sweep of sensitive pruning aggressiveness. 
Both methods have limited awareness of hardware efficiency: they use quantized codes to reduce computation and accesses to the heavy raw vectors, which may leave GPU bandwidth underutilized.


We propose \sysname, an accuracy- and hardware-aware GPU graph-ANNS method, to find the best accuracy-work balance and maximize hardware utilization.
We observe that different decisions in graph search have different precision requirements. Beam ranking and expander selection are \emph{precision-critical}: they determine the future traversal path, so small ordering errors can accumulate over iterations and slow convergence. In contrast, neighbor pruning is more \emph{error-tolerant}: it locally filters obviously unpromising candidates before exact evaluation. Therefore, given smaller gains on the GPU, approximate distances should not replace exact distances everywhere. Instead, they should be used only where their errors are less likely to disrupt the global search trajectory.

Following this principle, \sysname uses a hybrid-precision search strategy \cref{subsect:hybrid-precision}. It preserves exact distances for beam maintenance and expander selection, ensuring that the search follows nearly the same high-quality traversal path as exact GPU graph search. At the same time, it uses quantized distances only as pruning scores during neighbor expansion. 
This design reduces the number of expensive exact vector accesses and distance computations, while avoiding the convergence degradation caused by quantized beam ranking. We further propose adaptive code lengths and coalesced code loads to enhance performance.

Hybrid-precision pruning alone, however, does not fully unlock GPU performance. Once pruning removes many exact vector accesses, the search may expose unused memory bandwidth and parallelism. We thus introduce pruning- and hardware-aware \textit{speculative expansion} \cref{subsect:speculate}. Instead of expanding a single best beam node in each iteration, it can expand multiple promising nodes. This increases memory-level parallelism and reduces the number of sequential expansion rounds. Note that speculation alone does not improve GPU performance, as CAGRA may already fully utilize the GPU bandwidth. Crucially, speculation restores parallelism and is made work-efficient by pruning: pruning limits the number of candidates that survive speculative expansion, preventing the beam and candidate buffers from being flooded with low-value work. 

However, \textit{naively combining pruning with speculation is suboptimal}: the best pruning and speculation aggressiveness is not fixed, but depends on the dataset, GPU hardware capability, recall target, graph degree, and even the different phases (i.e., navigating phase and harvesting phase) of a single query search. 
To handle this, \sysname includes a lightweight \textit{bounded}, \textit{phase-adaptive} controller \cref{subsect:autotune}. The controller uses cheap online signals, including distance progress and beam-head updates, to adjust the pruning ratio $\rho$ and speculation degree $\theta$ during the search. Both $\rho$ and $\theta$ are bounded to avoid accuracy collapse and excessive candidate-buffer pressure. We set the $\theta$ bound from an analytical model of GPU bandwidth and occupancy, so it adapts across GPU models without tuning. 

We extend \sysname with multi-GPU and out-of-core support, and introduce pruning-aware caching and fetch to reduce data transfer overhead \cref{subsect:impl}.
We evaluate \sysname across various datasets, GPU models, recall targets, graph types/degrees, and quantizers. Results show that \sysname consistently and significantly improves the recall-QPS tradeoff. {On an L40S (H200) GPU, at 95\% recall@100, \sysname on average (geomean) improves QPS by 6.5$\times$ (4.4$\times$) over CAGRA/cuVS, 5.2$\times$ (5.5$\times$) over PathWeaver, and 4.6$\times$ (11.0$\times$) over Jasper.} 
\sysname uses {35\%--58\% less} memory than PathWeaver, and only {3\%--37\% more} memory than CAGRA. 
\sysname scales to 1B datasets with multi-GPU and out-of-core support: e.g., {it achieves 1.5M and 1.6M QPS for \siftb and \deepb at 95\% recall@100, and outperforms cuVS by 3.4$\times$ on 4$\times$H200 GPUs.} 

This paper makes the following contributions:

\begin{itemize}
    \item \textbf{Characterization of failed CPU-to-GPU transfers.}
    We show that directly applying CPU-style quantized beam ranking to GPU graph ANNS can hurt performance because approximate beam ordering slows convergence and increases search iterations. We also find that existing lightweight pruning is parameter-sensitive and non-robust, and naive speculation is ineffective.

    \item \textbf{Hybrid-precision graph search.}
    We introduce an accuracy-aware search strategy that uses exact distances for precision-critical beam ranking and expander selection, while using quantized distances only for error-tolerant neighbor pruning. This reduces exact distance work without perturbing traversal path.

    \item \textbf{Pruning- and hardware-aware speculative expansion.}
    We propose to couple hardware-aware speculation with quantized pruning. Pruning creates bandwidth and candidate-buffer slack, while speculation uses this slack to increase GPU parallelism.

    \item \textbf{GPU-aware speculation model and bounded autotuning.}
    We derive an analytical model that predicts the optimal speculation degree from GPU bandwidth, occupancy, and beam size. Combined with progress-driven pruning control and aggressiveness bounds, this eliminates per-workload and per-GPU tuning.

    \item \textbf{Scalable GPU system implementation and evaluation.}
    We implement \sysname with multi-GPU and out-of-core support, and evaluate it against CAGRA/cuVS, PathWeaver, and Jasper. Across diverse datasets, GPUs, graph types, and quantizers, \sysname delivers a substantially better throughput--recall tradeoff.
\end{itemize}

\sysname is open-sourced at https://github.com/bass-research-group/fastGANN.

\section{Background}

Approximate Nearest Neighbor Search (ANNS) in vector databases uses an \textit{index}~\cite{DiskANN} to navigate online search and collect candidates. 

\hlt{\textit{IVF index}} groups nearby data points into clusters~\cite{SPFresh}, and keeps a mapping from cluster centroids to data points. The index is space-efficient and works well in lower-dimensional spaces. However, its performance tends to decline in higher-dimensional spaces, with decreased recall or increased search work.
During the search, a query is first compared to cluster \emph{centroids}, to find the nearest or most relevant clusters. Then, only the relevant clusters are fully searched, and the closest points from these clusters are returned.

\hlt{\textit{Graph index}} constructs a proximity graph where data points are vertices, and pairs of vertices can be connected if they are close in some distance metric. 
Beam search~\cite{ParlayANN} is usually used to traverse this graph, with a priority queue to keep the top-$M$ vertices ($M$ is the beam size) ranked by their distances to the query.
$M$ is a key parameter that influences the accuracy of the search, and a larger capacity gives higher recall. 
Hence, $M$ is often varied to meet a required recall.
As the geometry of the points is abstracted as edges in the graph, this approach is less sensitive to the dimension of the data.
HNSW~\cite{HNSW} and Vamana~\cite{DiskANN} are popular graph indices.


\subsection{Quantization and Quantized ANN Search}

{Quantization} improves both search performance and memory footprint by storing the data in a compressed, encoded form. Many quantization schemes~\cite{PQ-NN, DeltaPQ, FINGER, RaBitQ, LVQ, SCANN} have been proposed for ANNS. Product quantization (PQ)~\cite{PQ-NN} splits each vector into several disjoint sub-vectors and independently quantizes each sub-vector using a small codebook learned via k-means. 
This enables fast distance estimation through precomputed lookup tables (LUT) between the query sub-vectors and codebook centroids. 


RaBitQ~\cite{RaBitQ} is a more recent quantization method that encodes each (normalized) vector as a binary string by randomly rotating it and taking the signs of its coordinates relative to a set of carefully constructed bi-valued reference vectors, achieving extreme compression (roughly 1 bit per dimension). Its key advantage over PQ is that it provides an unbiased estimator of the distance/inner product with rigorous error bounds, along with efficient bitwise distance computation. This combination of theoretical guarantees and high accuracy at low bit-rates has made RaBitQ (and its variants) an increasingly attractive alternative to PQ for large-scale ANNS. 
{TurboQuant~\cite{TurboQuant} is another recent quantization method that achieves similar compression ratio and accuracy behavior as RaBitQ.}

\textbf{Quantized search} methods leverage quantization to accelerate distance computations. By replacing full-precision distance evaluations with cheap table lookups or bitwise operations over compact codes, these methods can process far more candidates per unit time. BANG~\cite{BANG} applies product quantization (PQ) on the GPU, exploiting massive parallelism to accelerate PQ-based distance lookups for large-scale search. SymphonyQG~\cite{SymphonyQG} instead adopts RaBitQ for graph-based ANNS on the CPU, combining RaBitQ's low-bit codes and rigorous distance estimates with the high recall of graph traversal. IVF-RaBitQ~\cite{IVF-RaBitQ} brings RaBitQ to IVF-based ANNS on the GPU, using the inverted index to restrict the search to a few clusters while RaBitQ's efficient bitwise distance computation and unbiased estimator further speed up and tighten the candidate scoring. Together, these methods illustrate how the choice of quantizer (PQ vs. RaBitQ), index structure (graph vs. IVF), and hardware target (CPU vs. GPU) can be composed in different ways to accelerate ANNS.

\subsection{Parallel ANNS on CPU and GPU}
ParlayANN~\cite{ParlayANN} exploits fine-grained task parallelism and lock-free (deterministic) primitives to parallelize both ANNS index construction and search across CPU cores/threads. 
SymphonyQG~\cite{SymphonyQG} instead focuses on accelerating quantized search on the CPU: it tightly couples a graph index with RaBitQ quantization and optimizes the quantized distance computation using AVX SIMD instructions (fast-scan) together with a customized data layout that stores neighbor codes contiguously, improving cache locality and enabling batched, vectorized distance evaluation during graph traversal.

\begin{figure}[b]
    \centering
    \vspace{-5pt}
    \includegraphics[width=0.8\linewidth]{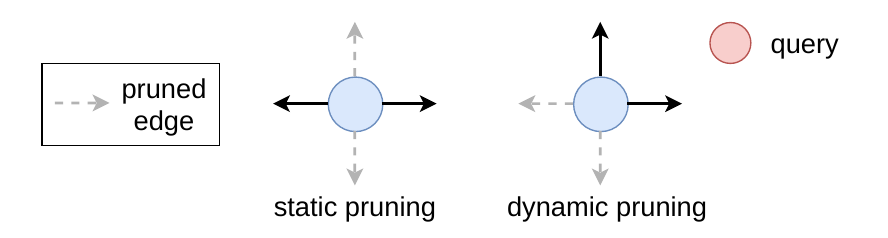}
    \vspace{-15pt}
    \caption{\small Static (query-agnostic) vs. dynamic (query-aware) pruning}
    \label{fig:static-vs-dynamic-pruning}
    \Description{}
\end{figure}

On the GPU side, there also exist ANNS solutions using a single GPU~\cite{Faiss-GPU, CAGRA, GGNN, SONG, RobustiQ}, out-of-core GPU~\cite{Hitcher, BANG}, and multi-GPU~\cite{PathWeaver}. The state-of-the-art graph-based single-GPU solution is CAGRA~\cite{CAGRA}, which redesigns graph-based ANNS around the GPU execution model: it builds a fixed-degree proximity graph well-suited to coalesced memory access and performs search with a warp/thread-block-parallel traversal that processes many candidates and neighbors simultaneously, hiding memory latency through massive parallelism. We use it as one of our baselines in this paper. Our techniques apply to out-of-core and multi-GPU scenarios too.

\subsection{Static and Dynamic Pruning in ANNS}

Pruning reduces search space by eliminating unnecessary search paths. In graph-ANNS, neighbors are not equally important at each node expansion~\cite{LEANN, PathWeaver}, and thus the traversal is faster if we prune the less important neighbors, without compromising accuracy. 

Existing works~\cite{LEANN,GraSP,DNG,PathWeaver} have explored pruning for ANNS. As shown in \cref{fig:static-vs-dynamic-pruning}, we classify them into \textit{static pruning}, i.e., edges get pruned before the query time, and \textit{dynamic pruning}, i.e., edges or neighbors are selected on-the-fly depending on their importance.

\hlt{Static pruning}.
GraSP~\cite{GraSP} identifies and removes redundant edges in similarity graphs. By utilizing an Annealable Similarity Graph (ASG) probabilistic model, GraSP learns which edges are critical for search queries and safely prunes the rest to reduce search latency without sacrificing accuracy.
LEANN~\cite{LEANN} implements a high-degree-preserving graph pruning strategy that retains critical hub nodes while removing redundant edges to significantly reduce index storage. This method facilitates a sparse, compressed representation for navigation and reconstructs vectors on-the-fly during search.
 
\hlt{Dynamic pruning}. 
PathWeaver~\cite{PathWeaver} proposes a data-filtering technique called direction-guided selection (DGS) to prune irrelevant search points, avoiding unnecessary memory accesses and expensive distance calculations.
Instead of computing distances to all neighboring points of a current candidate, it uses lightweight directional vectors to prune unpromising paths.
More specifically, it calculates the directional relationship between the query and the current node, and compares this query-to-node direction against a direction table by counting the matching sign bits, a.k.a., \emph{matching score}, for all neighbors. Neighbors with the highest score—meaning they are positioned logically in the direction of the target nearest neighbor—are selected. Nodes unaligned with the query's direction relative to the current node are discarded from the candidate pool.

\section{Limitations of Existing GPU Methods}
\label{sect:inefficiency}

While CAGRA~\cite{CAGRA} does not leverage quantized search as SymQG~\cite{SymphonyQG} does on CPU, directly applying quantized search for GPU, as Jasper and PathWeaver did, brings limited gain or even hurts GPU performance, as shown in \cref{fig:perf-compare}. 
In this section, we identify the cause: less gain but a larger penalty from approximation, due to differences between GPU and CPU architectures. Existing methods thus inevitably fall short because they have limited awareness of the hardware architecture \cref{subsec:low-hw-efficiency} and the accuracy-work tradeoff \cref{subsec:accuracy-risk}.

\subsection{Lack of Hardware Architecture Awareness}
\label{subsec:low-hw-efficiency}

SymQG accelerates search on CPU using RaBitQ~\cite{RaBitQ}. It estimates distances with quantized vectors and ranks beam entries using these estimates; exact distances are computed only when nodes are expanded. We refer to this method of leveraging quantization as \rrank (vs. our method \rprune; \texttt{Q} means \textit{Quantized}). Although \rrank reduces the cost of distance computation (DC) and brings speedups (1.5--4.5× reported) on CPUs, it is not effective on GPUs: In \cref{fig:perf-compare}, the GPU implementation of \rrank, i.e., Jasper, performs worse than the exact-distance GPU baseline, CAGRA. The reason is two-fold: (1) less gain and (2) a larger penalty for convergence, on GPUs than on CPUs. Let us first explain the reduced gain, and delay the discussion on the penalty to \cref{subsec:accuracy-risk}.

First, \textit{the GPU implementation does not inherit the full per-distance benefit observed on CPUs}. SymQG is optimized around CPU-specific mechanisms: FastScan-style SIMD execution, cache-friendly neighbor layouts, and efficient lookup-based accumulation. On GPUs, exact DC already maps well to the hardware through many parallel threads, coalesced vector loads, and fused arithmetic operations. Quantization reduces the amount of vector data and arithmetic, but it is not free: it requires accessing compressed codes and auxiliary factors, performing lookup or bit-level operations, and accumulating the estimated score. These operations may not utilize GPU lanes and memory bandwidth as efficiently as dense exact DC. Therefore, although quantized DC is still cheaper than exact DC, the relative per-candidate saving on GPUs is not necessarily as large as on CPUs, and cannot by itself guarantee an end-to-end speedup. 

\begin{figure}[t]
    \centering
    \includegraphics[width=0.99\linewidth]{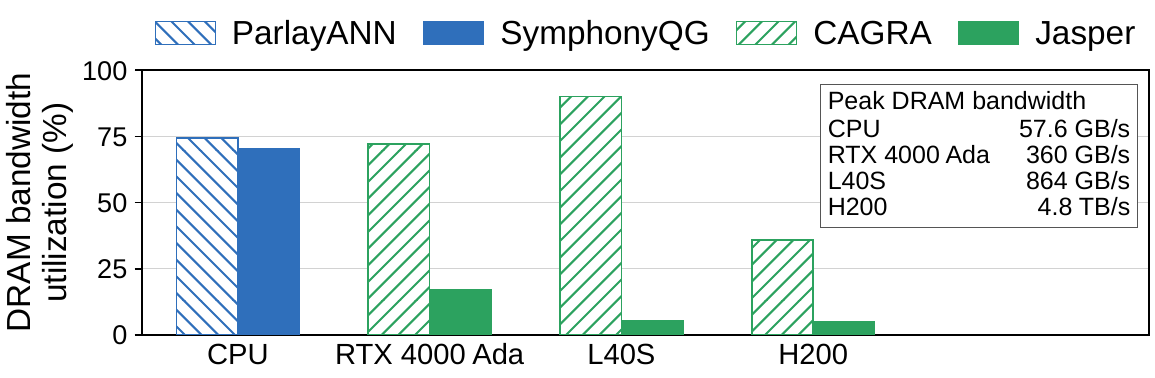}
    \vspace{-13pt}
    \caption{\small DRAM bandwidth utilization for \texttt{sift} at 95\% recall@100.}
    \vspace{-15pt}
    \label{fig:bw_underutilized}
    \Description{}
\end{figure}

Second, \textit{distance computation accounts for a smaller fraction of GPU search time than CPU search time}. Beam search consists mainly of distance computation and beam management. GPUs accelerate vector distance computation well through massive thread-level parallelism and wide memory bandwidth. In contrast, beam operations such as sorting, merging, and candidate management are less GPU-friendly. As a result, replacing exact distances with cheaper estimates has a smaller end-to-end impact on GPUs than on CPUs, as also reflected by the profiling breakdown in \cref{fig:breakdown}.

Except for the reduced gain on GPU, we find that Jasper's method also yields GPU hardware underutilization. As shown in \cref{fig:bw_underutilized}, ParlayANN and SymQG have similar CPU bandwidth utilization, as CPU bandwidth is relatively small and easy to saturate. On GPU, however, Jasper achieves very low bandwidth utilization: 18\%, 5\% and 5\% on RTX 4000 Ada, L40S and H200 GPUs, respectively. This is because quantization reduces the amount of exact vector access and candidate work per expansion. Existing methods use fixed search strategies and are fundamentally unable to adapt to different GPUs. 

Lastly, a specific limitation in PathWeaver is its tremendous space overhead due to the use of sign-bits. The sign-bits are used to check how much the direction between the parent (i.e., expander) node $u$ and its child (i.e., neighbor) aligns with the direction between $u$ and the query $q$. Thus, this method requires storing the sign-bits for every edge in the graph, i.e., the space overhead is $O(|E|)$. \cref{tab:memory} shows its prohibitive index sizes, and \cref{fig:multigpu} shows that it often runs out of memory for large datasets.

\noindent
\textit{\bf Takeaway.}
A CPU-oriented accuracy-work tradeoff does not work directly on GPU. Existing methods overlook the difference between GPU and CPU, and the difference across various GPU models. This leaves GPU hardware underutilized and hurts performance.

\begin{figure}[t]
    \centering
    \includegraphics[width=0.98\linewidth]{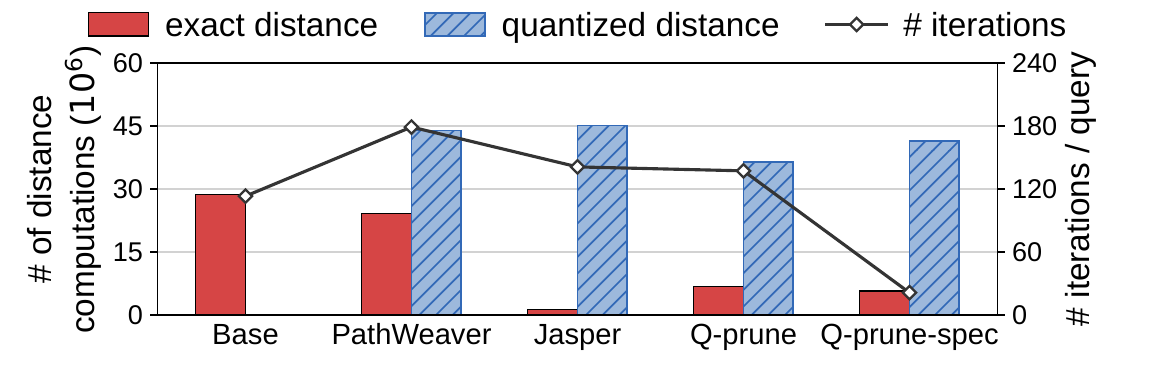}
    \vspace{-13pt}
    \caption{\small Distance computations on \sift at 95\% recall@100. \texttt{Base} is CAGRA. \rprune and \rprune-spec are our proposed methods. 
    }
    \vspace{-9pt}
    \label{fig:distance_count_sift}
\end{figure}

\subsection{Suboptimal Accuracy-Work Balance}
\label{subsec:accuracy-risk}

\begin{figure}[b]
    \centering
    \vspace{-5pt}
    \begin{subfigure}{0.48\linewidth}
        \centering
        \includegraphics[width=\linewidth]{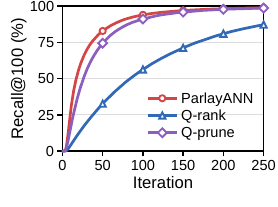}
        \vspace{-22pt}
        \caption{\small Convergence speed}
        \label{fig:convergence}
    \end{subfigure}
    \hfill
    \begin{subfigure}{0.48\linewidth}
        \centering
        \includegraphics[width=\linewidth]{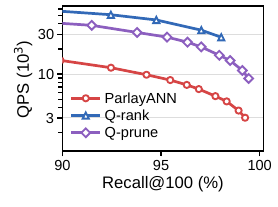}
        \vspace{-22pt}
        \caption{\small QPS--recall on CPU}
        \label{fig:rabitq-prune-cpu}
    \end{subfigure}
    \vspace{-8pt}
    \caption{\small The accuracy-work tradeoff on \deep at 95\%. (a) \rrank slows convergence due to quantized beam ranking; (b) \rrank is faster than \rprune on CPU because CPUs can absorb slower convergence through much cheaper distance estimates, but GPUs cannot. }
    \label{fig:hybrid-precision}
    \Description{Convergence behavior on GPU and CPU throughput comparison of RaBitQ-rank versus RaBitQ-prune.}
\end{figure}

Quantized search is not free. In particular, we find that \textit{quantized beam ranking can significantly slow convergence}. Beam ordering determines which node is expanded next. When quantized distances perturb this ordering, the search may follow a suboptimal traversal path and require more iterations to reach the same recall. \cref{fig:distance_count_sift} shows this effect with the number of exact and quantized distance computations (DCs) and the number of iterations: Jasper (using \rrank) reduces exact DCs, but it performs many more quantized DCs and requires more iterations. 

\cref{fig:convergence} further details this behavior: \rrank converges much more slowly than the exact-distance \base method when measured by search iterations. Each additional iteration also incurs beam-management work, since the candidate buffer must be sorted and merged back into the beam. On CPUs, the much cheaper quantized DC can compensate for these extra iterations, as shown in \cref{fig:rabitq-prune-cpu}. On GPUs, the smaller per-distance saving and higher beam-management overhead can outweigh the benefit.


PathWeaver~\cite{PathWeaver} scores the candidate neighbors and prunes low-score candidates before exact distance computation. It computes a sign-bit matching score that estimates whether a neighbor lies in the direction from the current node toward the query, as illustrated in \cref{fig:static-vs-dynamic-pruning}. {It also introduces a \emph{cool-down} phase at the end of the search, where pruning is disabled in certain percent of iterations to maintain accuracy.} This method can reduce work in `easy' settings, such as low top-$k$ (10) targets or high-degree (64) graphs. However, it performs poorly for the `hard', e.g., high-recall settings.



\begin{figure}[t]
    \centering
    \includegraphics[width=\linewidth]{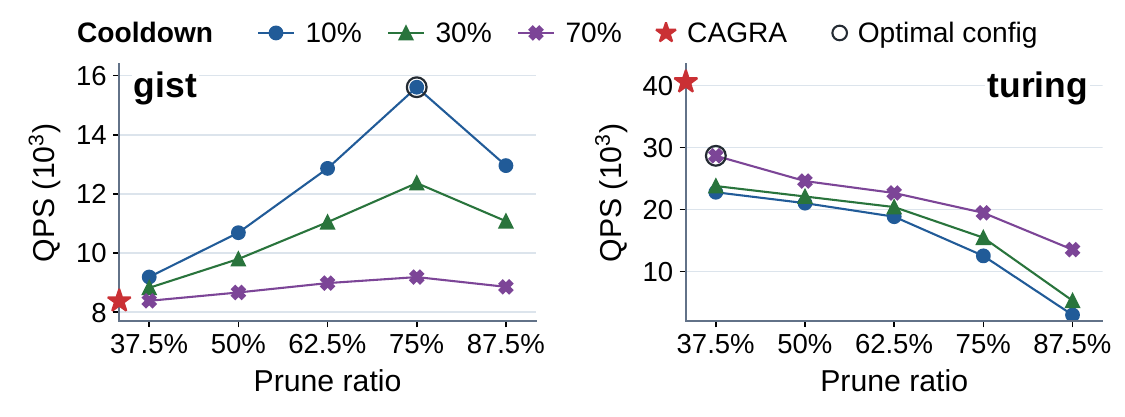}
    \vspace{-23pt}
    \caption{\small {PathWeaver QPS on \gist and \turing at 95\% recall@100, degree$\triangle=32$, under different pruning configurations.}}
    \vspace{-15pt}
    \label{fig:pathw_config}
    \Description{}
\end{figure}


\cref{fig:pathw_config} reports PathWeaver's QPS under different pruning configurations collected from a parameter sweep. First, PathWeaver's performance is very sensitive to pruning configurations: {\gist reaches its highest QPS at 75\% prune ratio and 10\% cooldown, while \turing peaks at 37.5\% prune ratio and 70\% cooldown. The QPS gap between the best and worst configuration is $1.9\times$ for \gist and $9.6\times$ for \turing. The best combination varies greatly across workloads, and a sub-optimal configuration may yield large QPS loss.}
PathWeaver thus requires a parameter sweep to find the best combination for every workload, which is impractical.
Moreover, this method is non-robust. Even with the best configuration, PathWeaver still cannot always outperform CAGRA (star in \cref{fig:pathw_config}). As the reliability of its scoring varies across workloads, for \turing, it has to prune conservatively and enable a long cooldown phase; otherwise a high prune ratio would significantly perturb the accuracy. It thus barely reduces distance computations, while still paying the overhead of computing scores, which is also a poor accuracy-work balance.


\noindent
\textit{\bf Takeaway.} 
Quantization remains useful on GPUs, but using it to steer the beam or for low-rank scoring is risky. Existing methods fail to balance accuracy and work in the search. 



\section{Balancing Accuracy and Efficiency}
\label{sect:design}

We first introduce an accuracy-aware \textit{hybrid-precision} search strategy in \cref{subsect:hybrid-precision} using exact distances in the beam and estimates only for pruning. As pruning leaves bandwidth underutilized, we introduce pruning-aware speculation in \cref{subsect:speculate}. Naively combining pruning and speculation leads to suboptimal performance (see \cref{fig:static-8-vs-32}). We thus develop adaptive autotuning in \cref{subsect:autotune} that adjusts search online.



\begin{figure*}[t]
    \centering
    \vspace{-9pt}
    \includegraphics[width=0.9\linewidth]{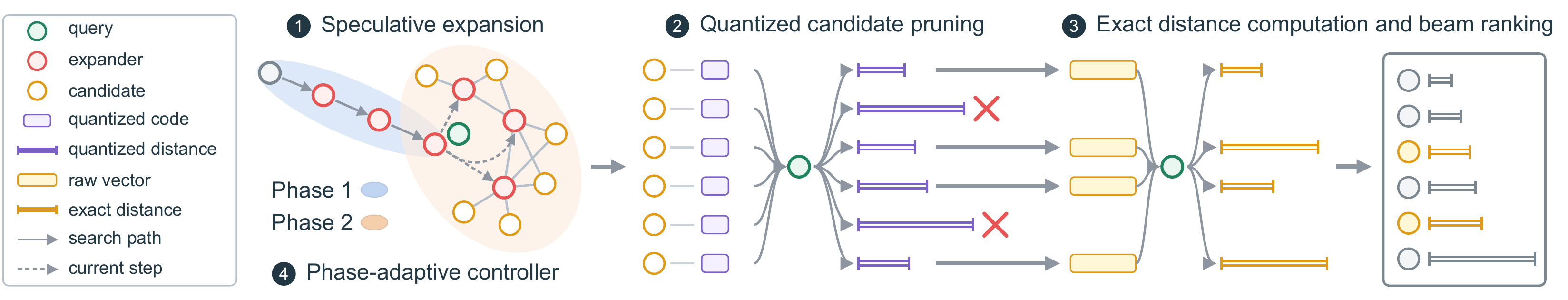}
    \vspace{-13pt}
    \caption{\small \sysname overview. \ding{183} quantized estimates (e.g., RaBitQ, TurboQuant) prune neighbors; \ding{184} exact distances rank the beam and select future expanders. \ding{182} Speculation consumes the parallelism exposed by pruning, and \ding{185} a Phase-adaptive controller tunes $\rho$ and $\theta$ online. }
    \vspace{-9pt}
    \label{fig:design-overview}
\end{figure*}

\subsection{Accuracy-aware Hybrid-precision Search}
\label{subsect:hybrid-precision}

\rrank uses quantized distance to rank the beam, so approximation errors can disorder candidates and lead the search along suboptimal paths (\cref{fig:convergence}). This is less harmful on CPUs, where quantized distance is much cheaper and can compensate for extra iterations. On GPUs, the per-distance benefit is smaller, and beam-management overhead is more visible, so slower convergence can offset the savings from quantization. Thus, we propose the \rprune method: \emph{approximation filters, while exact distances navigate}. Beam ranking and expander selection are precision-critical since ordering errors can redirect the traversal. Neighbor pruning is more error-tolerant because it only filters local candidates before exact evaluation. 

\cref{fig:design-overview} summarizes the design of \sysname. Each search iteration has four components. First, \ding{182} it speculatively expands up to $\theta$ promising beam nodes to expose sufficient GPU parallelism. Second, \ding{183} it uses quantized estimates as an approximate filter to prune unlikely neighbors. Third, \ding{184} it computes exact distances only for surviving candidates and uses them to update and rank the beam. Finally, \ding{185} a Phase-adaptive controller adjusts the pruning ratio $\rho$ and speculation degree $\theta$ online.
\sysname separates the precision requirements of different search stages. During neighbor selection \ding{183}, it uses quantized estimates only as pruning scores. During beam update and expander selection \ding{184}, it uses exact distances. This hybrid-precision strategy avoids using approximate scores to steer the traversal, while still reducing exact distance computations. As shown in \cref{fig:convergence}, unlike \rrank, \rprune preserves nearly the same iteration-level convergence as the baseline ParlayANN.

As shown in \cref{fig:distance_count_sift}, this design occupies a different point in the work--accuracy trade-off from prior methods. CAGRA-style search computes exact distances for every candidate, preserving accuracy but paying the full scoring cost. PathWeaver uses a very cheap sign-bit score for pruning, but the score can falsely discard useful candidates. \rrank uses quantized distances for beam ranking, reducing exact work but perturbing traversal decisions. \sysname (\rprune) keeps the beam exact and uses quant-code only for pruning, reducing exact work without sacrificing traversal quality.

\textit{The same trade-off is not necessarily optimal on CPUs}. As shown in \cref{fig:rabitq-prune-cpu}, both \rrank and \rprune outperform the CPU baseline, but \rrank is faster. This is because CPUs benefit more from replacing exact distances with quantized estimates: the quantized distance path in SymphonyQG is heavily optimized with FastScan-style SIMD execution. Thus, on CPUs it is often worthwhile to use quantized distances more aggressively, even if doing so drastically increases the number of iterations. On GPUs, the more performant and robust strategy is to keep exact distances for traversal-control decisions and use quantization only for pruning.

\noindent
{\bf Adaptive quant-code}. To avoid the large space overhead suffered by PathWeaver, we use per-node, instead of per-edge, quant-code, similar to IVF-RaBitQ~\cite{IVF-RaBitQ} and Jasper~\cite {Jasper}. Unlike them, which use a fixed number of bits $N_B$ across datasets, we develop an adaptive rule:  For a dataset with dimension $\mathcal{D}$, we use the smallest $N_B$ that minimizes its inner-product estimation error, and pick $N_B \in \{1, 2, 4\}$ to pack the quantized code evenly into 32-bit words. We adopt the empirical error formula of extended RaBitQ~\cite{ExtRaBitQ}: with more than 99.9\% probability the absolute error of the estimated inner product satisfies $\epsilon < c_\epsilon \cdot 2^{-B} / \sqrt{\mathcal{D}}$, where $c_\epsilon = 5.75$. We set $\epsilon = 0.1$, where accuracy does not degrade for low-dim data while not wasting bits on high-dim data. Based on this model, the best value of $N_B = 1$ for $\mathcal{D} \ge 827$, $N_B = 2$ for $207 \le \mathcal{D} < 827$, and $N_B = 4$ for $\mathcal{D} < 207$, which aligns with our observed best $N_B$ from exhaustive sweeps.

\noindent
{{\textbf{Coalescing adaptive quant-code.}}
Accesses to the per-node quantized code are randomly spread across the whole codebook, due to the random graph traversal. {To coalesce the accesses on the GPU for our adaptive quant-code, \sysname divides the warp into sub-warps of $L \in \{1, 2, 4, 8\}$ lanes, chosen according to the code length}, and assigns one neighbor's code to each sub-warp. The lanes of a sub-warp load consecutive 16-byte chunks of the same neighbor's quantized code, so each neighbor's load is coalesced within the sub-warp. \sysname issues {4--8$\times$ fewer code} load instructions than Jasper's fixed 8-lane sub-warps with 4-byte loads {and avoids having idle lanes when a neighbor's code is smaller than 32-byte}. 

To control pruning aggressiveness, \sysname uses a pruning ratio $\rho$, which specifies the fraction of neighbors filtered before exact evaluation. The best $\rho$ changes across datasets, recall targets, and search phases. \cref{subsect:autotune} describes how to adjust $\rho$ online.

\subsection{Hardware- and Pruning-aware Speculation}
\label{subsect:speculate}

\cref{subsec:low-hw-efficiency} shows GPU underutilized with pruning. \textit{Speculative expansion} can be used to increase parallelism and GPU utilization. Standard beam search expands the best unexpanded beam node at each iteration. This greedy strategy gives a fast traversal path, but it serializes node expansion. Speculation~\cite{Optimistic} relaxes this order by expanding multiple promising beam nodes at once. We denote the number of expanded nodes per iteration by the speculation degree $\theta$. 

Prior work on CPU~\cite{iQAN} shows performance gains using speculation for small-batch search, where a single query does not saturate hardware resources. In large-batch GPU search, however, speculation alone is ineffective since large-batch search already exposes substantial inter-query parallelism and is bandwidth-bound. In \cref{fig:speculation}, increasing $\theta$ from 1 to 8 monotonically reduces QPS. \cref{fig:speculation-util} explains why: the GPU is already bandwidth-bound, so additional expansion parallelism does no help. On larger $\theta$, speculation generates many candidates, increasing on-chip buffer pressure and beam-management overhead. The search then spends more time processing candidates rather than making useful traversal progress.

\begin{figure}[b]
    \centering
    \vspace{-8pt}
    \begin{subfigure}{0.48\linewidth}
        \centering
        \includegraphics[width=\linewidth]{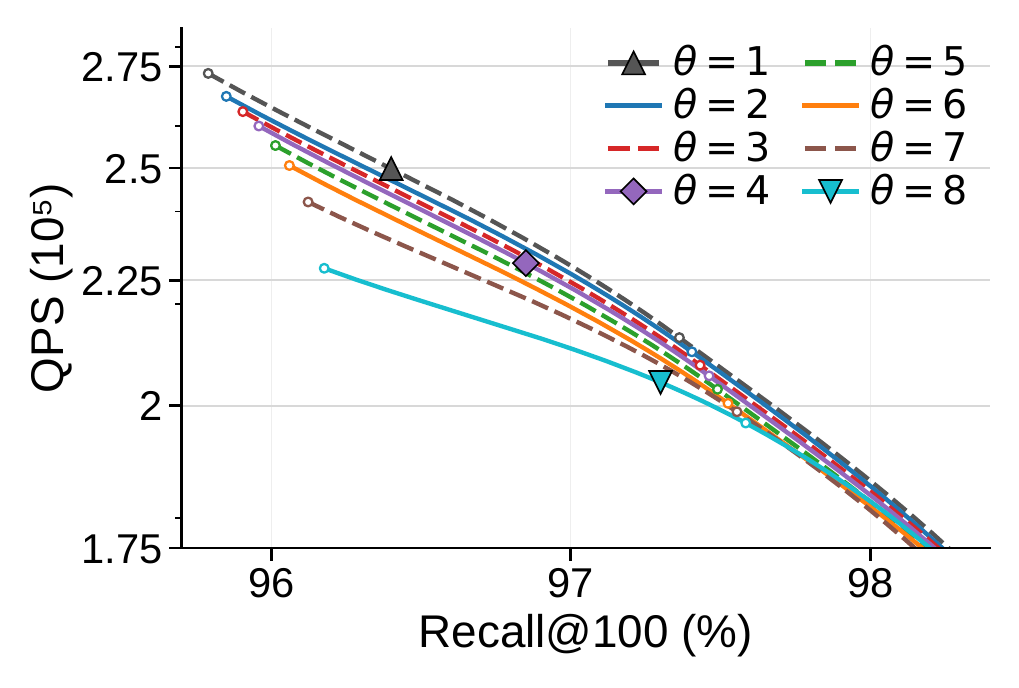}
        \vspace{-18pt}
        \caption{\footnotesize Recall--QPS as $\theta$ from 1 to 8.}
        \label{fig:speculation}
    \end{subfigure}
    \hfill
    \begin{subfigure}{0.5\linewidth}
        \centering
        \includegraphics[width=\linewidth]{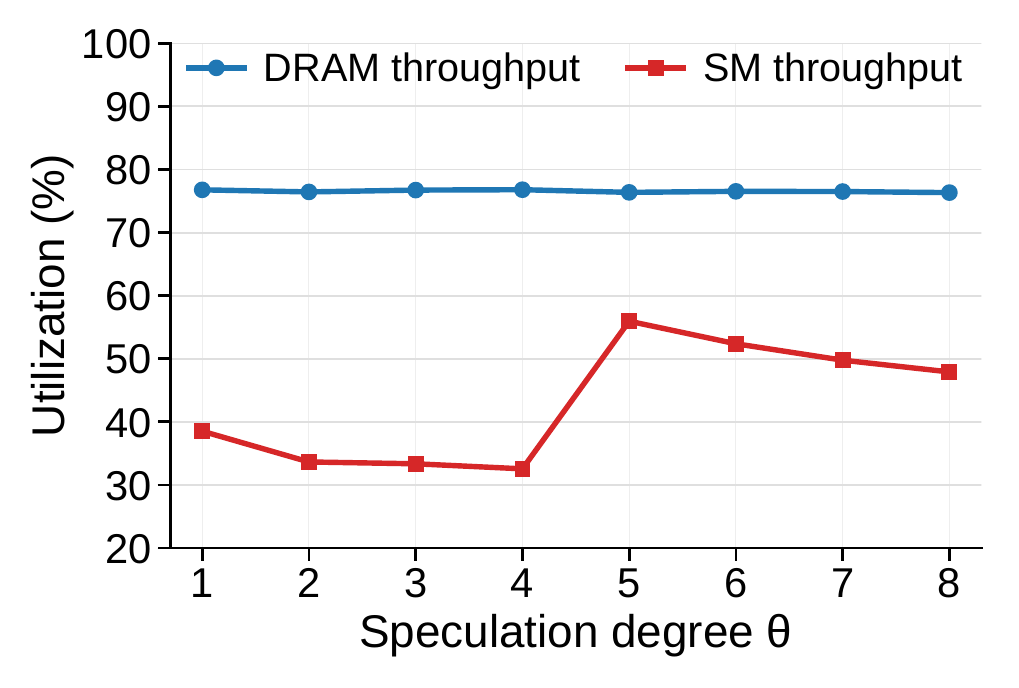}
        \vspace{-18pt}
        \caption{\footnotesize DRAM and SM utilization vs.\ $\theta$.}
        \label{fig:speculation-util}
    \end{subfigure}
    \vspace{-7pt}
    \caption{\small Speculation alone provides no benefit on GPU: under bandwidth saturation, a larger speculation degree $\theta$ adds redundant work and beam-management pressure without creating useful parallelism. \ 
    }
    \vspace{-13pt}
    \label{fig:speculation-combined}
    \Description{Recall--QPS and GPU utilization as a function of speculation degree.}
\end{figure}

Our hybrid-precision pruning changes this balance. By filtering candidates before exact vector access, \rprune reduces memory traffic and exact distance work, creating spare bandwidth and candidate-buffer capacity. \sysname uses this opportunity to enable speculative expansion. Pruning and speculation compensate for each other's limitations. Pruning alone reduces work but may leave GPU resources underutilized. Speculation alone increases parallelism but can flood the candidate buffer with low-value work. Combining them makes speculation work-efficient: pruning limits the candidates generated by each speculative expander, while speculation uses the saved bandwidth to expand multiple promising beam nodes per iteration. Thus, it reduces unnecessary distance computations and also the number of sequential expansion rounds.

Our speculation (\cref{fig:design-overview} \ding{182}) is also aware of hardware architectures to better leverage bandwidth offered in various GPU models. In \cref{fig:bw_underutilized}, we see that Jasper is oblivious to the peak bandwidth offered by different GPU architectures, thus causing even lower utilization on higher-bandwidth GPUs like H200. To address this, our adaptive control in \cref{subsect:autotune} takes hardware capability into consideration and adjusts the speculation degree $\theta$ accordingly without tuning. 

\begin{algorithm}[b]
\small
\caption{Hybrid-precision, Parallelism-aware Vector Search}
\label{algo:search}
\begin{algorithmic}[1]
\State \textbf{Input:} query $q$, embeddings $E$, graph $G$ of degree $\Delta$, beam size $M$
\State \textbf{Output:} Approximate $k$ nearest neighbors of $q$

\State Select a seed node $s$ from $G$ as the start point 
\State $Q \gets \emptyset$ \Comment{beam of capacity $M\ge k$, sorted by distance to $q$}
\State {mark $s$ as visited}; $d_s \gets$ \Call{Dist}{$E[s], q$}; $Q$.insert($s, d_s$) \Comment{insert seed} 
\State $\rho \gets \rho_0$;  d$_{0} \gets$ d$_{1} \gets d_s$; $S \gets$ false   \Comment{$S$ indicates Phase 1 or 2}
    \While{exists unexpanded nodes in $Q$}
        \State {$\theta$, $\rho \gets$ \Call{UpdateParam}{$Q$, $S$, $\rho$, d$_{0}$, d$_{1}$, $d_s$}} \Comment{\cref{algo:autotuning}}
        \State $C \gets \emptyset$ \Comment{candidate set}
        \State {$W\gets \{ w\in Q \mid w$ is unexpanded $\}_{\theta}$} \Comment{{\small up to} top-$\theta$ expanders}
        \ParFor{each vertex $w \in W$} \Comment{speculation}
            \State $m \gets \lceil(1-\rho)\Delta\rceil$ \Comment{\# candidates after pruning}
            \State {mark $w$ as expanded}
            \State {$U \gets \{\,v \in$ \adj(w) $\mid v$ is unvisited$\}$} \Comment{ collect candidates}
            \If {{$|U|>m$}} 
                \For{each $v \in$ $U$}
                    \State {$\hat{d}_v \gets \Call{QuantDist}{q,v}$} \Comment{quantized distance}
                \EndFor
                \If{$Q$.tail != NULL} \State {$m \gets$ max(1, min($m$, |$\{v\in U | \hat{d}_v < Q[k].d\}$|))} 
                \EndIf
                \State {$U \gets \operatorname{Top}_{m}(U)$ by $\hat{d}$} \Comment{candidate pruning}
            \EndIf
            \For{each $u \in$ $U$}
                \State {mark $u$ as visited} \Comment{deduplicate using atomics}
                \State {$d_u \gets \Call{Dist}{E[u], q}$} \Comment{exact distance}
            \EndFor
            \State $C_w \gets U$ \Comment{local candidate buffer}
        \EndParFor
        \State $C \gets \bigcup_{w\in W} C_w$, {sort $C$ by $d_u$}
        \State merge $C$ with $Q$, and $Q$ keeps the closest $M$ nodes
        \State {d$_{0} \gets$ d$_{1}$, d$_{1} \gets$ d($Q$.head)} \Comment{update distance progress}
    \EndWhile
    \State \Return first $k$ nodes in $Q$
\end{algorithmic}
\end{algorithm}

\cref{algo:search} shows the search algorithm. It starts from a seed node $s$, computes its exact distance to the query, and inserts it into the beam $Q$ (Lines 3--5). The beam has capacity $M$ and is always ranked by exact distance. At each iteration, the controller selects the speculation degree $\theta$ and pruning ratio $\rho$ (Line 8). It then selects up to the top-$\theta$ unexpanded beam nodes as expanders (Line 10).

Each expander is processed in two stages. First, \sysname collects unvisited neighbors and computes quantized distances for them (Lines 14--17). It keeps only the top $m=\lceil(1-\rho)\Delta\rceil$ neighbors (Line 12) according to the estimated distances (Line 17). When the beam is already full, it also applies a lightweight threshold filter: candidates whose estimated distance is worse than the beam tail are unlikely to enter the bounded beam and can be skipped (Line 19). This second-level pruning further reduces exact distance work with negligible recall impact in our experiments. Second, \sysname computes exact distances for the surviving candidates (Lines 21--23), merges them into the beam, and keeps only the closest $M$ nodes (Line 26). The beam-head distance is then recorded as the online progress signal for autotuning (Line 27).

\begin{figure}[t]
    \centering
    \vspace{-9pt}
    \includegraphics[width=\linewidth]{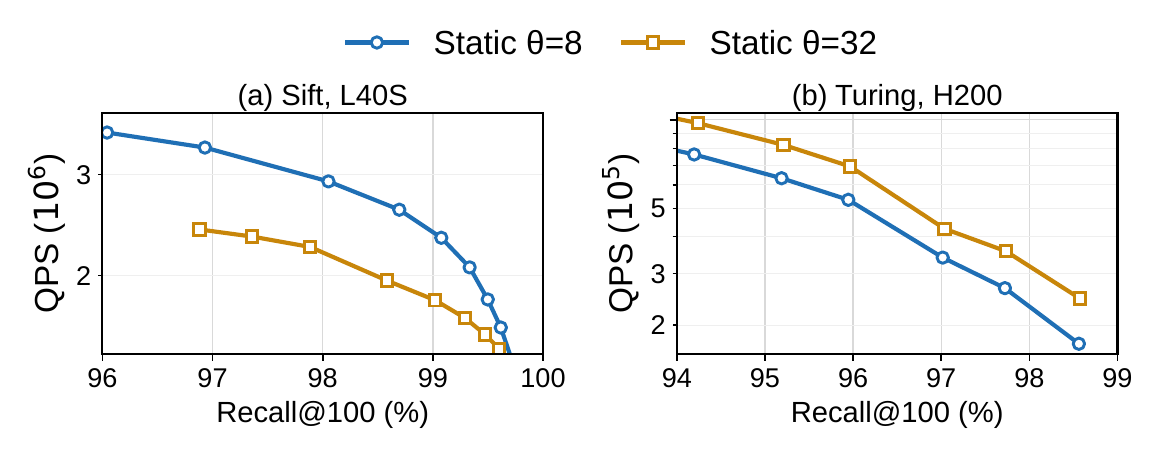}
    \vspace{-25pt}
    \caption{\small Static setting comparison between $\theta=8$ and $\theta=32$. Neither setting always performs the best across various datasets and GPUs.}
    \vspace{-13pt}
    \label{fig:static-8-vs-32}
\end{figure}

\subsection{Adaptive Parameter Tuning}
\label{subsect:autotune}

By coupling pruning and speculation, \sysname exposes two runtime knobs: pruning ratio $\rho$ and speculation degree $\theta$. The best values vary across datasets, recall targets, GPU models, and search phases, motivating an adaptive controller. As shown in \cref{fig:static-8-vs-32}, {the best $\theta$ is 8 for \sift on L40S GPU, while 32 is the best for \turing on H200 GPU. Fixing $\theta$=32 causes a 28\% slowdown on the left, while setting $\theta$=8 loses 24\% performance on the right.} This means a naive combination of pruning with speculation is insufficient: any fixed combination of $\rho$ and $\theta$ that works best for one workload and hardware configuration may perform poorly in another. 


Here is the tradeoff. Increasing $\rho$ reduces exact-distance work, but if pruning becomes too aggressive, useful candidates are removed and more expansions are needed. Increasing $\theta$ reduces sequential beam-management rounds, but once GPU bandwidth or candidate-buffer capacity is saturated, more parallelism is not beneficial, while redundant work and queue overhead increase. Therefore, for each workload and search phase, there is a balance among pruning ratio, speculation, and hardware capability.

We propose a \emph{bounded phase-adaptive controller} (\cref{fig:design-overview} \ding{185}) to determine $\rho$ and $\theta$ without sweep-tuning used in PathWeaver. Our design has two features. First, it is \textit{phase-adaptive}, based on the two-phase behavior\footnote{In Phase-1, the traversal navigates from the seed toward the query's neighborhood; In Phase-2, the search focuses on collecting candidates in the query neighborhood.} observed in prior work~\cite{VBASE}. Second, it is bounded by safety guards, $\hat{\rho}$ and $\hat{\theta}$, to avoid overly aggressive search.

From our extensive experiments, we observe that accuracy is sensitive in Phase-1, as aggressive pruning may perturb the path; speculation may delay progress by expanding lower-priority nodes. In Phase-2, more aggressive pruning and speculation are beneficial because many candidates are locally redundant.
Thus, the controller starts with a conservative $\rho$ and $\theta$=1 to preserve traversal quality, gradually increases pruning, and enables speculation when stepping into Phase-2. This avoids per-workload tuning while preventing overly aggressive pruning or speculation from hurting recall.

For pruning, the controller uses a simple progress-based confidence model. 
At the beginning of the search, the seed node is far from the query, so the controller has low confidence that pruning a neighbor will not remove a useful path toward the query. 
As the beam head moves closer to the query, the search becomes more localized, and pruning becomes safer. 
We therefore treat distance progress as a proxy for confidence: larger reductions in the beam-head distance allow the controller to increase the pruning ratio more aggressively.
Let $\text{d}_{old}$ and $\text{d}_{new}$ be the beam-head distances in two consecutive iterations, and let $\text{d}_{seed}$ be the initial seed distance. Since the beam is ranked by exact distance, beam-head progress is a reliable signal. We update
$
\rho_{new}=\rho_{old}+(\hat{\rho}-\rho_0)\cdot
(\text{d}_{old}-\text{d}_{new})/\text{d}_{seed}
$
clipped by $\hat{\rho}$. Once the search enters Phase-2, it directly uses $\hat{\rho}$.

With this design, we can simply pick insensitive ${\rho}_0$=1-$\frac{16}{\Delta}$ and ${\theta}_0$=1, as confirmed by our sensitivity study in \cref{fig:sensitivity}. We also observe that $\hat{\rho}$=1-$\frac{4}{\Delta}$ always works optimally or near-optimally, thus avoiding tuning. The next question is how to determine $\hat{\theta}$. For this, we build the following model to predict it before the search starts:
\vspace{-3pt}
\begin{equation}
\label{eq:theta-select}
\hat{\theta}=\mathcal{S}(M, \Delta)=\operatorname*{arg\,min}_{}
\left[\frac{\alpha}{\theta \cdot Q_{\mathrm{res}}(\theta)}+\Bigl(1+\frac{\theta}{M}\Bigr)\frac{\beta}{B}\right]
\end{equation}


\begin{figure}[t]
    \centering
    \includegraphics[width=\linewidth]{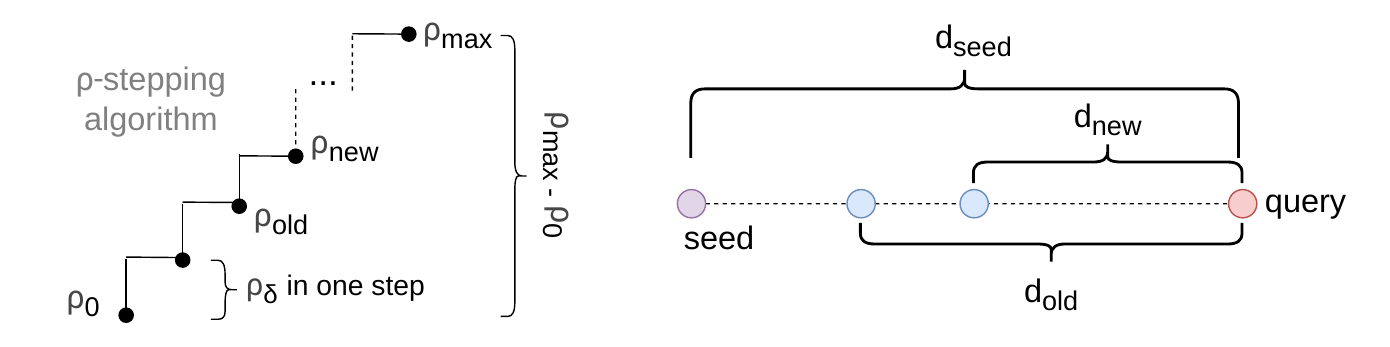}
    \vspace{-24pt}
    \caption{\small $\rho$-stepping (left) is driven by distance progress (right).}
    \vspace{-13pt}
    \label{fig:rho-stepping}
\end{figure}

{where {$\alpha$ is an empirical constant\footnote{{$\alpha$ captures sort, merge overheads in a search iteration that is independent of expander count. We find {$\alpha=2\mu$s} works well empirically.}} for the fixed cost of one iteration}, {$Q_{\mathrm{res}}(\theta)=\min(N_{\mathrm{SM}}\,n_{\mathrm{CTA}}(\theta),\,N_q)$ is the number of concurrent resident queries on the GPU, evaluated from the number of SMs $N_{\mathrm{SM}}$, the resident thread blocks per SM $n_{\mathrm{CTA}}(\theta)$ at the given $\theta$, and the batch size $N_q$}. $M$ is the beam size. $\beta$ is the number of DRAM bytes one expander reads: the quantized codes for all $\Delta$ neighbors, and the raw vectors for only $(1-\hat{\rho})\Delta$ pruning survivors. $B$ is the GPU’s peak DRAM bandwidth. {$\operatorname*{arg\,min}$ evaluates the cost of each candidate $\theta$ at its own residency $Q_{\mathrm{res}}(\theta)$ and keeps the cheapest.}}

Our model is derived by balancing the two effects of speculation: expanding $\theta$ parents per iteration cuts the number of iterations, but some of those expansions are redundant and incur extra cost.

{\textbf{Iteration Counts Drop.} Let $E$ be the number of node expansions that Phase-2 needs with $\theta=1$, which also takes $E$ iterations. 
Expanding $\theta$ parents per iteration makes roughly $\theta/M$ fraction\footnote{$\theta$>1 may expand nodes that $\theta$=1 would never pick, which incurs wasted work. The waste grows with $\theta$ as more suboptimal expanders are picked, and drops with $M$ as a larger beam can retain more nodes and is less likely to kick out unexpanded nodes.} of expansions redundant, which increases the total number of node expansions in Phase-2 to about $E(1+\theta/M)$, while the number of iterations drops from $E$ to $E(1+\theta/M)/\theta$. 


{\textbf{Time Per Iteration Grows.} Each iteration costs a fixed constant $\alpha$ plus the cost of its $\theta$ expanders. Since compute overlaps with memory access and all {$Q_{\mathrm{res}}(\theta)$}} resident queries share the GPU memory bandwidth $B$, expansion time is dominated by its memory access, {and each expander costs a query $T_{\mathrm{var}}(\theta) = Q_{\mathrm{res}}(\theta)\,\beta/B$}. An iteration thus takes $\alpha+\theta\,T_{\mathrm{var}}(\theta)$.}

\textbf{Balance Both Sides.} The Phase-2 search time is the number of Phase-2 iterations times the time per iteration: 
{
\[
\frac{E(1+\theta/M)}{\theta}\left(\alpha+\theta\,T_{\mathrm{var}}(\theta)\right)
= E\left(\frac{\alpha}{\theta}+\frac{\alpha}{M}+\left(1+\frac{\theta}{M}\right)T_{\mathrm{var}}(\theta)\right).
\]
}

This approximates the serial cost of one query at a given $\theta$. As GPU offers high inter-query parallelism, $Q_{\mathrm{res}}$ number of queries can stay resident across SMs simultaneously, and the average cost per query is therefore the serial cost divided by $Q_{\mathrm{res}}$.
{$E$ and $\alpha/M$ can be dropped as $\theta$-independent constants: $\frac{\alpha}{\theta \cdot Q_{\mathrm{res}}(\theta)}+\Bigl(1+\frac{\theta}{M}\Bigr)\frac{\beta}{B}$; so the model captures two $\theta$-dependent terms of the query cost, using only quantities known before launch: the per-iteration fixed work, which can be amortized over $\theta$ expanders and $Q_{\mathrm{res}}$ concurrent queries, and the memory traffic, which grows with $\theta$ due to redundant expansions.} We select the $\theta$ as \cref{eq:theta-select} with the lowest average cost.



{In our implementation, given a thread block size, we assume $W$ is the number of warps in the block. To balance the workload across warps, we choose only $\theta$ that is a multiple of $W$, and empirically, $\theta \in$ [$W, 8W$] always covers the optimal option.}
{Across {108 (6 GPU $\times$ 3 degree $\times$ 6 dataset)} workloads, our $\hat{\theta}$ predicted by \cref{eq:theta-select} picks the best or second-best ${\theta}$ (obtained from exhaustive sweeps) for {$93\%$} of the cases, and has at most {11.6\%} QPS loss relative to the best ${\theta}$'s QPS, while fixed ${\theta}$ suffers from {17.8\%} to {41.3\%} in the worst case.}

In summary, ${\theta}_0$=1 is insensitive (\cref{fig:sensitivity}). Our ${\rho}$ stepping design makes ${\rho}_0$ and $\hat{\rho}$ insensitive, thus we pick ${\rho}_0$=1-$\frac{16}{\Delta}$ and $\hat{\rho}$=1-$\frac{4}{\Delta}$. We determine $\hat{\theta}$ using Eq.~\eqref{eq:theta-select}. \cref{algo:autotuning} shows the controller details.


\begin{algorithm}[t]
\small
\caption{Bounded Phase-adaptive Parameter Tuning }
\label{algo:autotuning}
\begin{algorithmic}[1]

\State $\hat{\theta} \gets \mathcal{S}(M, \Delta)$ \Comment{input- \& hardware-aware selection, Eq.~\eqref{eq:theta-select}}
\State $\rho_0\gets 1-\frac{16}{\Delta}$, $\theta_0 \gets 1$, $\hat{\rho} \gets 1-\frac{4}{\Delta}$ \Comment{insensitive parameters}
\item[] 

\Procedure{UpdateParam}{$Q$, \textbf{ref }$S$, $\rho\prime$, dist$_{old}$, dist$_{new}$, dist$_{seed}$}
    \If{$S$ = true} \Comment{Phase 2}
        \State $\theta \gets \hat{\theta}$ \Comment{speculation enabled}
        \State ${\rho} \gets \hat{\rho}$
    \Else \Comment{Phase 1}
        \State $S \gets$ \Call{PhaseChanged}{$Q$} 
        \State $\theta \gets \theta_0$ \Comment{speculation disabled}
        \State {${\rho} \gets \min\!\left(\hat{\rho},\ \rho\prime + (\hat{\rho}-\rho_{0}) \cdot \frac{\text{dist}_{\mathrm{old}}-\text{dist}_{\mathrm{new}}}{\text{dist}_{\mathrm{seed}}}\right)$} \Comment{$\rho$-stepping}
    \EndIf
        
\State \Return $\theta$, ${\rho}$

\EndProcedure
\item[]

\Procedure{PhaseChanged}{$Q$} \Comment{$I_{max}$=4, empirical and insensitive}
    \If{$Q$.head unchanged for $I_{max}$ iterations} 
         \Return true
    \Else\ \Return false
    \EndIf
\EndProcedure
\end{algorithmic}
\end{algorithm}

\subsection{Scalability support} \label{subsect:impl}

\noindent
{\bf Multi-GPU support}. We extend \sysname to support multi-GPU. For fairness, we use the same partitioning method as in cuVS: given $n$ GPUs, the dataset is randomly partitioned into $n$ equally sized shards. A graph is then constructed for each shard and loaded into a GPU's memory. At query time, all queries are copied to all GPUs, and independent searches are performed in parallel. Once done, the results from all shards are merged to generate the final results.

\begin{table}[b]
\centering
\small
\setlength{\tabcolsep}{3pt}
\caption{\small Comparing node scoring methods for out-of-core caching on RTX4000 Ada, at 95\% recall@100. SVF: SVFusion; $\delta_{in}$: in-degree.
}
\vspace{-9pt}
\resizebox{\columnwidth}{!}{%
\begin{tabular}{l|rrr|rrr|rrr|rrr}
\Xhline{2\arrayrulewidth}
 & \multicolumn{3}{c|}{\sifth}
 & \multicolumn{3}{c|}{\deeph}
 & \multicolumn{3}{c|}{\spacevh}
 & \multicolumn{3}{c}{\turingh} \\
\cline{2-13}
 & SVF & $\delta_{in}$ & Ours
 & SVF & $\delta_{in}$ & Ours
 & SVF & $\delta_{in}$ & Ours
 & SVF & $\delta_{in}$ & Ours \\
\hline
hit rate (\%)
 & 62.0 & 66.4 & 76.8
 & 44.2 & 46.6 & 59.0
 & 69.7 & 74.1 & 85.1
 & 39.8 & 41.6 & 43.3 \\

\Xhline{2\arrayrulewidth}
\end{tabular}}
\label{tab:cache_score}
\end{table} 

\noindent
{\bf Out-of-core support}. {We extend \sysname to out-of-core GPU setting by adding on-demand CPU-to-GPU fetch support.} We introduce two optimizations to reduce PCIe data transfer overhead.

\noindent
\textbf{(1) \emph{Pruning-aware caching}}: The GPU memory is used as a cache of the CPU memory. In addition to search states, we allocate GPU memory to statically cache partial input data, in this priority order:  quantized code, hot vectors (nodes) and their neighbor lists, cold vectors and their neighbor lists. Except for entry nodes and high in-degree nodes, hot nodes are identified using \emph{pruning-aware} scoring:
let $\mathbf{p}_v$ be the number of incoming 2-hop paths ending at \(v\), in which each hop is among the {top-$x$ ($x$ set to $\Delta$/2 empirically)} out-edges of its parent node. 
The more such paths lead to \(v\), the more likely \(v\) will be visited, and we cache nodes in decreasing order of $\mathbf{p}_v$. We choose 2-hop so that the parent on the path itself is also reachable after pruning, which provides a better estimate than 1-hop only. More than 2-hop brings no further gain.
{As shown in \cref{tab:cache_score}, across the 100M datasets on RTX4000 Ada (20GB GDDR6) GPU, our scoring method improves the cache hit rate by 3--15\% over SVFusion's method, and improves \sysname QPS by $1.25\times$ on average.}

\noindent
\textbf{(2) \emph{Pruning-aware fetch}}: 
{We first introduce \textit{coupled vector-list fetch}, i.e., when a neighbor node $v$ survives pruning and misses in the cache, we fetch its raw vector, along with its neighbor list (i.e., prefetched and buffered). This hides the latency when the list is needed later.}
For even more PCIe-bound cases (cache is too small), a survivor node $v$ that misses in the cache is inserted into the beam with key $\hat{d}-\epsilon$ ($\hat{d}$ is the quantized distance, $\epsilon$ is the error bound), flagged as `estimated', and we fetch nothing yet. Its raw vector and neighbor list is only fetched when $v$ is selected as an expander. Across all 1B datasets, this saves 30\%-40\% of the DRAM reads.

\section{Evaluation}
\label{sect:eval}

\cref{tab:datasets} summarizes the datasets used in our evaluation. By default, we use SymphonyQG graph~\cite{SymphonyQG} with degree $\Delta$=32, top-$k$=100, and RaBitQ. Index sizes are detailed in \cref{tab:memory}. We include a sensitivity study for various quantizers in \cref{tab:quantizers}, graph types in \cref{fig:sensitivity_graph_structure}, $\Delta$ and $k$ in \cref{tab:degree_topk}. We evaluate on various NVIDIA GPUs in \cref{tab:gpus}. CPU results are collected on an AMD Ryzen 7 9700X 8-core processor with 186 GB system memory. We report search quality as recall (the fraction of ground-truth nearest neighbors returned) and performance/throughput as queries per second (QPS).

\begin{table}[b]
\centering
\small
\caption{\small Input datasets from~\cite{Big-ANN}.}
\vspace{-11pt}
\setlength{\tabcolsep}{3pt}
\resizebox{\columnwidth}{!}{%
\begin{tabular}{l|rrrcc}
\Xhline{2\arrayrulewidth}
\textbf{Dataset} & \textbf{\#Base $N$} & \textbf{Dim $\mathcal{D}$} & \textbf{\#Query} & \textbf{DType} & \textbf{Distance} \\ \hline
\texttt{sift}    & 1M, 100M, 1B & 128         & 10K, 100K, 100K & float, uint8, uint8 & L2 \\
\texttt{deep}    & 1M, 100M, 1B & 256, 96, 96 & 1K, 100K, 100K  & float              & L2 \\
\texttt{turing}  & 1M, 100M, 1B & 100         & 100K            & float              & L2 \\
\texttt{spacev}  & 1M, 100M, 1B & 100         & 29K, 88K, 88K   & float, int8, int8  & L2 \\
\texttt{t2i}     & 1M, 100M, 1B & 200         & 100K            & float              & IP \\
\texttt{gist}    & 1M           & 960    & 1K              & float              & L2 \\
\Xhline{2\arrayrulewidth}
\end{tabular}%
}
\label{tab:datasets}
\end{table}

\begin{figure*}[t]
    \centering
    \includegraphics[width=0.939\textwidth]{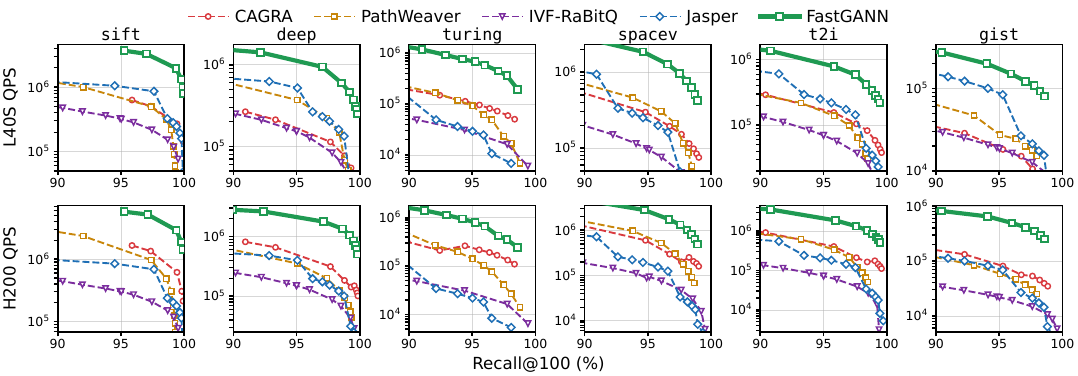}
    \vspace{-13pt}
    \caption{\small Recall-QPS comparison of \sysname against GPU baselines ($k$=100, degree $\Delta=32$, Jasper uses per-node 4-bit RaBitQ). 
    }
    \label{fig:recall_qps}
\end{figure*}

\hlt{Baselines.}
We compare against CAGRA~\cite{CAGRA}, PathWeaver~\cite{PathWeaver} and Jasper~\cite{Jasper} on the GPU. We use default configurations for CAGRA and Jasper. PathWeaver requires parameter sweeps, and we report the best configuration per dataset. 
Our reported QPS covers the GPU-side search, including query quantization and LUT preparation. Base vectors and the index are loaded once at startup and amortized across all queries, while query and result transfer times are negligible (1\%) with respect to end-to-end time and are overlappable with computation; these costs are identical for all GPU-resident baselines and therefore do not affect the relative comparison.
We compare end-to-end performance in \cref{subsect:end2end} and index sizes in \cref{subsect:memory-usage}. We explain performance attribution via ablation study in \cref{subsect:ablation}, and include a detailed analysis and sensitivity study in \cref{subsect:sensitivity}.

\begin{table}[b]
\centering
\small
\caption{\small \sysname QPS speedup on various GPUs at 95\% recall @100, averaged (geomean) across six 1M datasets. *Ada generation.}
\vspace{-9pt}
\begin{tabular}{l|cccccc}
\Xhline{2\arrayrulewidth}
 & \textbf{RTX2K*} & \textbf{RTX4K*} & \textbf{A40} & \textbf{L40S} & \textbf{A100} & \textbf{H200} \\ \hline
vs.\ CAGRA      & 3.93$\times$ & 4.68$\times$ & 3.67$\times$ & 6.45$\times$ & 4.71$\times$ & 4.42$\times$ \\
vs.\ PathW      & 3.65$\times$ & 3.82$\times$ & 2.80$\times$ & 5.17$\times$ & 4.42$\times$ & 5.45$\times$ \\
vs.\ Jasper     & 4.38$\times$ & 4.24$\times$ & 3.37$\times$ & 4.62$\times$ & 13.72$\times$ & 10.96$\times$ \\
\Xhline{2\arrayrulewidth}
\end{tabular}
\label{tab:gpus}
\end{table}

\subsection{End-to-end Search Performance} \label{subsect:end2end}

\cref{fig:recall_qps} compares \sysname with baselines across 6 datasets. \sysname consistently achieves the best recall-QPS trade-off across all datasets and GPU models. At 95\% recall@100, on L40S, \sysname improves throughput over CAGRA by {5.0--9.1$\times$ (geomean 6.5$\times$)}, over the best-tuned PathWeaver configuration by {3.0--7.6$\times$ (geomean 5.2$\times$)}, over IVF-RaBitQ~\cite{IVF-RaBitQ} by {7.3--25.3$\times$ (geomean 12.8$\times$)}, and over Jasper (4-bit RaBitQ by default) by {2.0--23.9$\times$ (geomean 4.6$\times$)}. On H200, \sysname is on average {4.4$\times$, 5.5$\times$, 23.7$\times$, and 11.0$\times$} faster than CAGRA, PathWeaver, IVF-RaBitQ, and Jasper.

IVF-RaBitQ is the fastest IVF-based solution. But since it is the only non-graph solution here, it is expected that its performance is the worst among all solutions. PathWeaver barely improves performance over CAGRA, because the $k$=100 and degree $\Delta=32$ setting here is more challenging for accuracy preservation than the setting ($k$=10, $\Delta=64$) tested in the PathWeaver paper~\cite{PathWeaver}. Please see \cref{tab:degree_topk} for various $\Delta$ and $k$ results. Other than performance, we find that manual tuning is a big burden for PathWeaver users.

Across datasets and GPU models, Jasper exhibits unstable relative performance against CAGRA. For high-dimensional datasets like \gist, Jasper improves performance over CAGRA, due to the reduction in distance computations; it is still slower than \sysname, which achieves a better work-accuracy balance, plus, our speculation further boosts performance. On H200, Jasper is consistently slower than CAGRA. {This is because H200 offers much higher bandwidth than other GPUs, while Jasper is oblivious to this and has extremely low bandwidth utilization.}
Note that Jasper is significantly slower on \turing, which is a hard dataset where all methods need a large beam size (about 700) to reach 95\% recall; for Jasper, a large beam size means high control overhead: every iteration they need a full sorting and deduplication on the whole beam. This cost grows dramatically as the beam size increases. 

\cref{tab:gpus} shows the average (geomean) speedup across six 1M datasets on six different GPU models. We consistently observe significant speedups across GPU architectures. {Note that \sysname is 13.7$\times$ and 11.0$\times$ faster than Jasper on high-bandwidth GPUs, A100 and H200, thanks to our hardware-aware speculation.}

\subsection{{Memory Usage and Large Datasets}}
\label{subsect:memory-usage}

\begin{table}[b]
\centering
\footnotesize
\setlength{\tabcolsep}{1.6pt}
\caption{\small Index size (GiB), $\Delta$=32. In addition to CAGRA's base vectors and graph, PathWeaver adds (per-edge) 1-sign-bit code, Jasper uses 4-bit RaBitQ code, and ours adds variable-bit$^{1,2,4}$ RaBitQ code. 
} 
\vspace{-9pt}
\begin{tabular}{l|rrr|rr|rr|rr}
  \Xhline{2\arrayrulewidth}
 & \multicolumn{3}{c|}{\textbf{CAGRA}} & \multicolumn{2}{c|}{\textbf{PathWeaver}} & \multicolumn{2}{c|}{\textbf{Jasper}} & \multicolumn{2}{c}{\textbf{\sysname{}}} \\
\textbf{Dataset} & \textbf{Base} & \textbf{Graph} & \textbf{Total} & \textbf{Codes} & \textbf{Total} & \textbf{Codes} & \textbf{Total} & \textbf{Codes} & \textbf{Total} \\ \hline
\texttt{sift}    & 0.48 & 0.12 & \textbf{0.60} & 0.48 & \textbf{1.07} & 0.07 & \textbf{0.66} & 0.07$^{4}$ & \textbf{0.66} \\
\texttt{deep}    & 0.95 & 0.12 & \textbf{1.07} & 0.95 & \textbf{2.03} & 0.13 & \textbf{1.20} & 0.07$^{2}$ & \textbf{1.14} \\
\texttt{turing}  & 0.37 & 0.12 & \textbf{0.49} & 0.48 & \textbf{0.97} & 0.07 & \textbf{0.56} & 0.07$^{4}$ & \textbf{0.56} \\
\texttt{spacev}  & 0.37 & 0.12 & \textbf{0.49} & 0.48 & \textbf{0.97} & 0.07 & \textbf{0.56} & 0.07$^{4}$ & \textbf{0.56} \\
\texttt{t2i}     & 0.75 & 0.12 & \textbf{0.86} & 0.83 & \textbf{1.70} & 0.10 & \textbf{0.96} & 0.13$^{4}$ & \textbf{0.99} \\
\texttt{gist}    & 3.58 & 0.12 & \textbf{3.70} & 3.58 & \textbf{7.27} & 0.45 & \textbf{4.15} & 0.13$^{1}$ & \textbf{3.82} \\
\hline
\sifth   & 11.92 & 11.92 & \textbf{23.84} & 47.68 & \textbf{71.53}  & 6.71  & \textbf{30.55} & 6.71$^{4}$  & \textbf{30.55} \\
\deeph   & 35.76 & 11.92 & \textbf{47.68} & 35.76 & \textbf{83.45}  & 5.22  & \textbf{52.90} & 6.71$^{4}$  & \textbf{54.39} \\
\turingh & 37.25 & 11.92 & \textbf{49.17} & 47.68 & \textbf{96.86}  & 5.59  & \textbf{54.76} & 6.71$^{4}$  & \textbf{55.88} \\
\spacevh & 9.31 & 11.92 & \textbf{21.23} & 47.68 & \textbf{68.92} & 5.59 & \textbf{26.82} & 6.71$^{4}$ & \textbf{27.94} \\
\ttoih   & 74.51 & 11.92 & \textbf{86.43} & 83.45 & \textbf{169.87} & 10.06 & \textbf{96.49} & 12.67$^{4}$ & \textbf{99.09} \\
\hline
\siftb   & 119.21 & 119.21 & \textbf{238.42} & 476.84 & \textbf{715.26}  & 67.06  & \textbf{305.47} & 67.06$^{4}$  & \textbf{305.47} \\
\deepb   & 357.63 & 119.21 & \textbf{476.84} & 357.63 & \textbf{834.47}  & 52.15  & \textbf{528.99} & 67.06$^{4}$  & \textbf{543.89} \\
\turingb & 372.53 & 119.21 & \textbf{491.74} & 476.84 & \textbf{968.58}  & 55.88  & \textbf{547.62} & 67.06$^{4}$  & \textbf{558.79} \\
\spacevb &  93.13 & 119.21 & \textbf{212.34} & 476.84 & \textbf{689.18}  & 55.88  & \textbf{268.22} & 67.06$^{4}$  & \textbf{279.40} \\
\ttoib   & 745.06 & 119.21 & \textbf{864.27} & 834.47 & \textbf{1698.73} & 100.58 & \textbf{964.85} & 126.66$^{4}$ & \textbf{990.93} \\
\Xhline{2\arrayrulewidth}
\end{tabular}
\label{tab:memory}
\end{table}

\begin{figure}[t]
    \centering
    \includegraphics[width=0.90\linewidth]{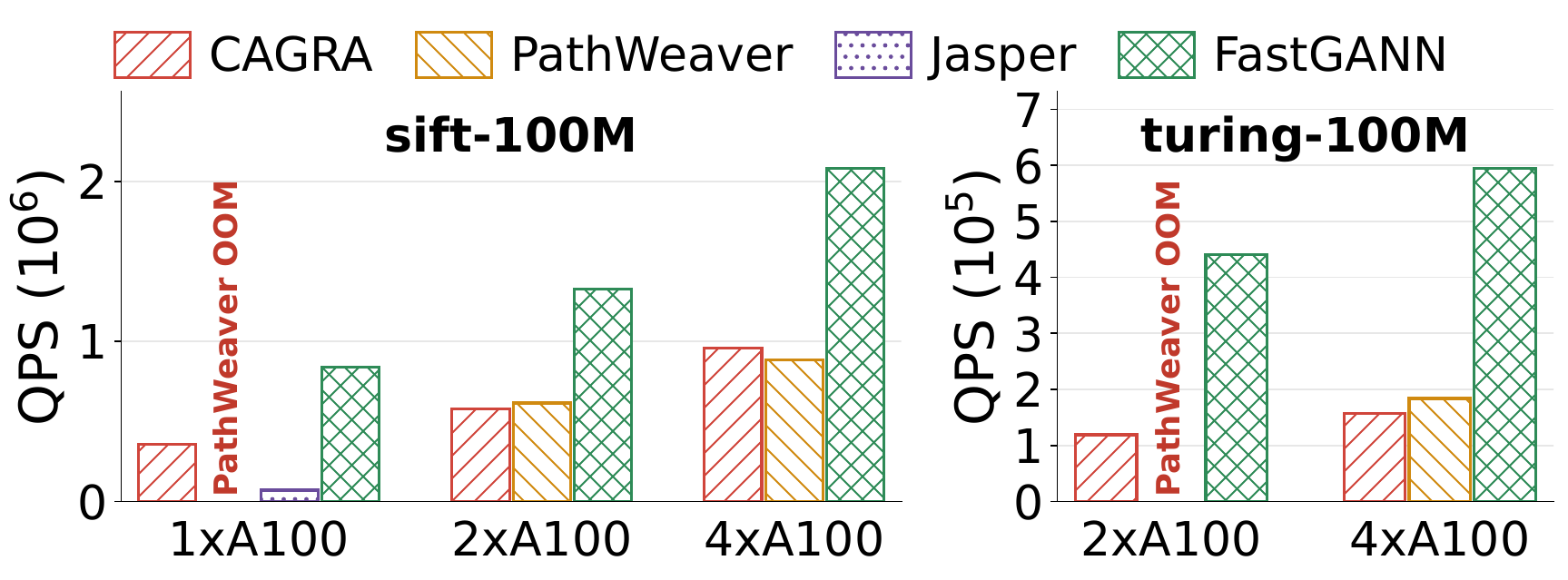}
    \vspace{-13pt}
    \caption{\small QPS on large datasets ($\Delta$=32, recall@100=95\%). {Jasper does not support multi-GPU. Each A100 GPU has 40G memory.} }
    \vspace{-8pt}
    \label{fig:multigpu}
\end{figure}

\cref{tab:memory} compares the memory consumption against baselines. CAGRA is the baseline without quantized code. PathWeaver uses sign-bit code per-edge, which causes a significant index inflation over CAGRA, e.g., 3$\times$ for \sifth. Jasper and \sysname use per-node RaBitQ code, and thus result in much smaller space overhead, e.g., 28\% for \sifth and 14\% for \deeph over CAGRA. Note that \sysname varies the number of RaBitQ bits based on each dataset's dimensionality, and thus can save space against Jasper on high-dimensional datasets like \gist.
{Overall, \sysname uses {35\%--58\% less} memory than PathWeaver, and only {3\%--37\% more} memory than CAGRA.} {On 100M datasets, \sysname's quant-codes are slightly ($\le28\%$) larger than Jasper's. \sysname adopts the same Walsh--Hadamard rotation method from SymphonyQG, which pads the code dimension to a power of two with 16-byte alignment. In comparison, Jasper applies a dense $d\times d$ rotation at the raw dimension and packs codes at 4-byte alignment. Using Jasper's dense rotation and 4-byte-aligned codes lowers QPS by about 10\%.} 

\begin{table}[b]
\centering
\small
\vspace{-5pt}
\setlength{\tabcolsep}{3pt}
\caption{\small QPS speedup of \sysname over GustANN~\cite{GustANN} and SVFusion~\cite{SVFusion} at 95\% recall@100 over 100M datasets.}
\vspace{-9pt}
\resizebox{\columnwidth}{!}{%
\begin{tabular}{c|c|rrrrr}
\Xhline{2\arrayrulewidth}
vs. & GPU & \sift & \deep & \spacev & \turing & Geomean \\ \hline
\multirow{2}{*}{GustANN}  & A100    & {$16.73\times$} & {$10.53\times$} & {$13.28\times$} & {$3.07\times$} & {$9.21\times$} \\
& RTX4000 & {$3.00\times$}  & {$3.43\times$} & {$2.81\times$} & {$3.72\times$} & {$3.22\times$} \\ \hline
\multirow{2}{*}{SVFusion} & A100 & {$34.45\times$} & {$45.89\times$} & {$67.26\times$} & {$20.61\times$} & {$38.48\times$} \\
& RTX4000 & {$23.15\times$} & {$31.60\times$} & {$45.37\times$} & {$17.26\times$} & {$27.51\times$} \\
\Xhline{2\arrayrulewidth}
\end{tabular}}
\vspace{-3pt}
\label{tab:100M-ooc}
\end{table}

{On single L40S GPU, CAGRA graph construction takes 6263s for \sifth and 4947s for \deeph, while \sysname codebook construction takes only 89s and 74s, about 1.5\% of the graph construction time, so the codebook construction overhead is negligible.} 

\begin{table}[t]
\centering
\small
\setlength{\tabcolsep}{3pt}
\caption{\small {QPS at 95\% recall@100 over 1B datasets on H200. CAGRA runs out of memory for \ttoi; GustANN does not support IP distance.}}
\vspace{-9pt}
\resizebox{\columnwidth}{!}{%
\begin{tabular}{l|cccccc}
\Xhline{2\arrayrulewidth}

 & \sift & \deep & \spacev & \turing & \ttoi \\ \hline
{\sysname} 4$\times$H200 & {1.47M} & {1.62M} & {0.90M} & {0.57M} & {16.2K} \\
vs.\ CAGRA   & {$2.95\times$} & {$3.88\times$} & {$3.79\times$} & {$3.22\times$} & {OOM} \\ \hline
{\sysname} 1$\times$H200 & {71.3K} & {35.1K} & {16.9K} & {33.3K} & {5.7K} \\
vs.\ GustANN & {$2.35\times$} & {$2.00\times$} & {$1.52\times$} & {$1.28\times$} & {N/A} \\ 


\Xhline{2\arrayrulewidth}
\end{tabular}}
\label{tab:1B}
\end{table}

\cref{fig:multigpu} shows performance on two 100M datasets (the other datasets are similar in trend). PathWeaver runs out of memory for \sifth with one A100 and for \turingh with two A100s, due to its excessive edge-wise code sizes. Jasper does not support multi-GPU and thus can not run \turingh.
For both datasets, \sysname achieves significant speedups over all baselines. For example, on \sifth, it outperforms Jasper by {$11.96\times$} on a single A100; it is {2.35$\times$, 2.31$\times$ and 2.17$\times$} faster than CAGRA on 1, 2, and 4 GPUs, respectively; it outperforms PathWeaver by {2.16$\times$ and 2.36$\times$} on 2 and 4 GPUs. 
On \turingh, \sysname is {3.71$\times$ and 3.77$\times$} faster than CAGRA on 2 and 4 GPUs, and {$3.24\times$} faster than PathWeaver on 4 GPUs.
\sysname also scales with GPUs: it achieves {0.84M, 1.33M, and 2.08M} QPS for \sifth using 1, 2, and 4 GPUs.
Note that for \turingh, CAGRA runs out of memory (OoM) with one A100, so we omit it.
With 2×A100, across four 100M datasets (\ttoih OoM for CAGRA), \sysname is on average (geomean) {2.92$\times$} faster than CAGRA.
With 4×A100, across all five 100M datasets, \sysname is on average {3.02$\times$ and 2.52$\times$} faster than CAGRA and PathWeaver. 
{Our speedups over CAGRA on 100M datasets are slightly smaller than those on 1M datasets, because \sifth switches to uint8 from \sift's float type, and \deeph shrinks to 96 dim from \deep's 256.}

We compare to out-of-core solutions in \cref{tab:100M-ooc}. In our evaluation, GustANN always outperforms the other out-of-core solutions~\cite{AMG,BANG,FlowANN}, which we omit from reporting. 
We test on two GPU models, A100 (40G) and RTX4000 Ada (20G). We omit \ttoih as GustANN does not support IP distances. Both \sysname and GustANN are much faster than SVFusion because SVFusion does not leverage quantization.
\sysname is consistently faster than GustANN: {9.2$\times$} and {3.2$\times$} speedup on A100 and RTX4000 Ada, respectively. The speedups are smaller on RTX4000 Ada because caching is not effective due to the limited GPU memory capacity. Nevertheless, we are still faster because GustANN uses PQ to rank the beam and thus converges much slower than our pruning. 

\sysname scales to billion-scale datasets.  ~\cref{tab:1B} shows the QPS and speedups over CAGRA on 4$\times$H200, 
and over GustANN on 1$\times$H200. To the best of our knowledge, \sysname is the first to achieve above 1M QPS for \siftb and \deepb at high recall. On average, \sysname is {3.4$\times$ faster} than CAGRA on 4 GPUs {and 1.7$\times$ faster than GustANN} on a single GPU.

\subsection{Ablation Study} \label{subsect:ablation}

\begin{figure}[b]
    \centering
    \vspace{-13pt}
    \includegraphics[width=\linewidth]{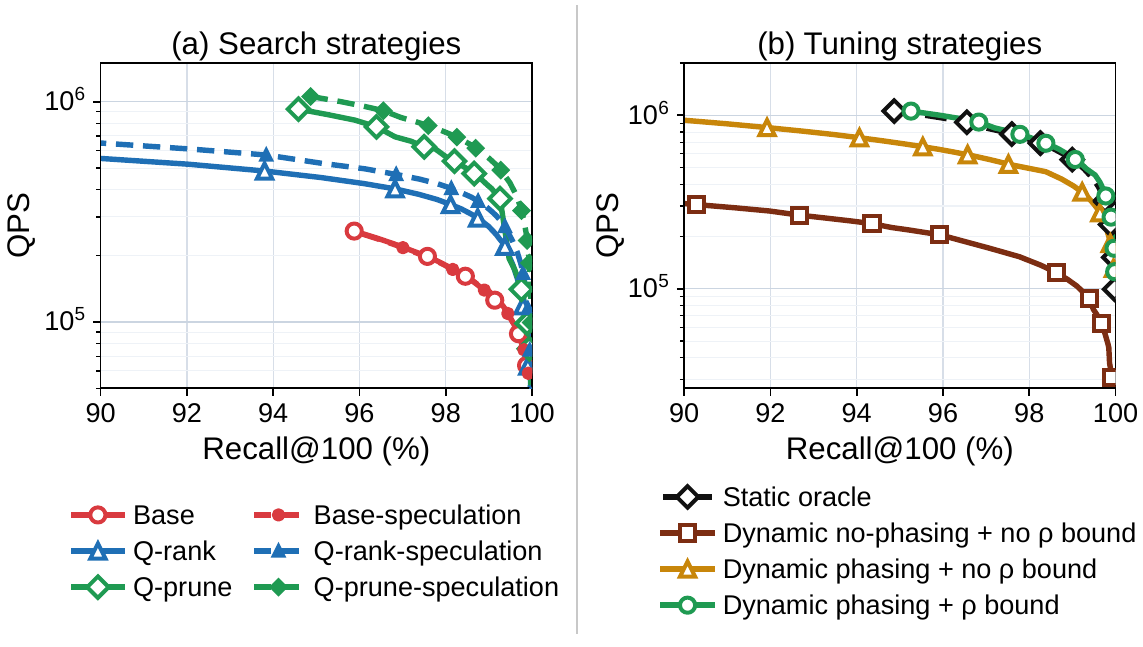}
    \vspace{-27pt}
    \caption{\small Ablation of (a) search \& (b) tuning strategies using \sift. }
    \vspace{-3pt}
    \label{fig:ablation}
\end{figure}

To attribute \sysname's improvement to its components, we include an ablation study. Upon \base which performs the same as CAGRA, we add either technique, \rrank or \rprune. Upon each of them, we further apply speculation to it. In \cref{fig:ablation} (a), dashed curves represent those that apply speculation on their non-speculative counterparts, e.g., red-solid is \base and red-dashed is \texttt{Base}+speculation. For all variants that require parameter tuning, we use their best hand-tuned configurations, and leave our autotuning ablation to \cref{fig:ablation} (b).
First, \cref{fig:ablation} (a) shows that speculation is not effective for \base, because \base is already bandwidth-bound, and adding speculation would not gain. For both \rrank and \rprune, however, speculation improves performance, while \rprune benefits more from it. This is expected as they both employ quantization, which reduces the accesses to the raw vectors, while \rprune prunes unpromising candidates, further reducing memory accesses. These reductions thus provide spare bandwidth for speculation. Meanwhile, pruning alone can improve performance over \base, while {\small \rprune-speculate} (green-dashed) further boosts it. This confirms that the combined design is robust: pruning controls the work introduced by speculation, while speculation restores the parallelism that pruning alone may remove.

\cref{fig:ablation} (b) shows the ablation for parameter tuning strategies. We use the static-oracle (black-dashed) as the baseline, which manually tunes all the combinations of the pruning ratio $\rho$ and the speculation degree $\theta$, and picks the best. This baseline is apparently impractical, but it is only used here to show the benefit of our dynamic tuning strategies. Our online tuning strategy in \cref{subsect:autotune} involves two key components: bounding and phase-adaptive. So the ablation first removes both and then adds them back one at a time. The naive dynamic strategy (brown curve) performs poorly as it has no phase awareness or bounding protection. The yellow curve adds back the phase awareness with adaptive control on $\theta$ and $\rho$, which is lifted up close to static-oracle. Lastly, adding the bounds for $\theta$ and $\rho$ further improves performance since the bounds can protect accuracy from collapsing and avoid unnecessary extra work.

\subsection{Detailed Profiling and Sensitivity Analysis}
\label{subsect:sensitivity}

\begin{figure}[t]
    \centering
    \includegraphics[width=0.9\linewidth]{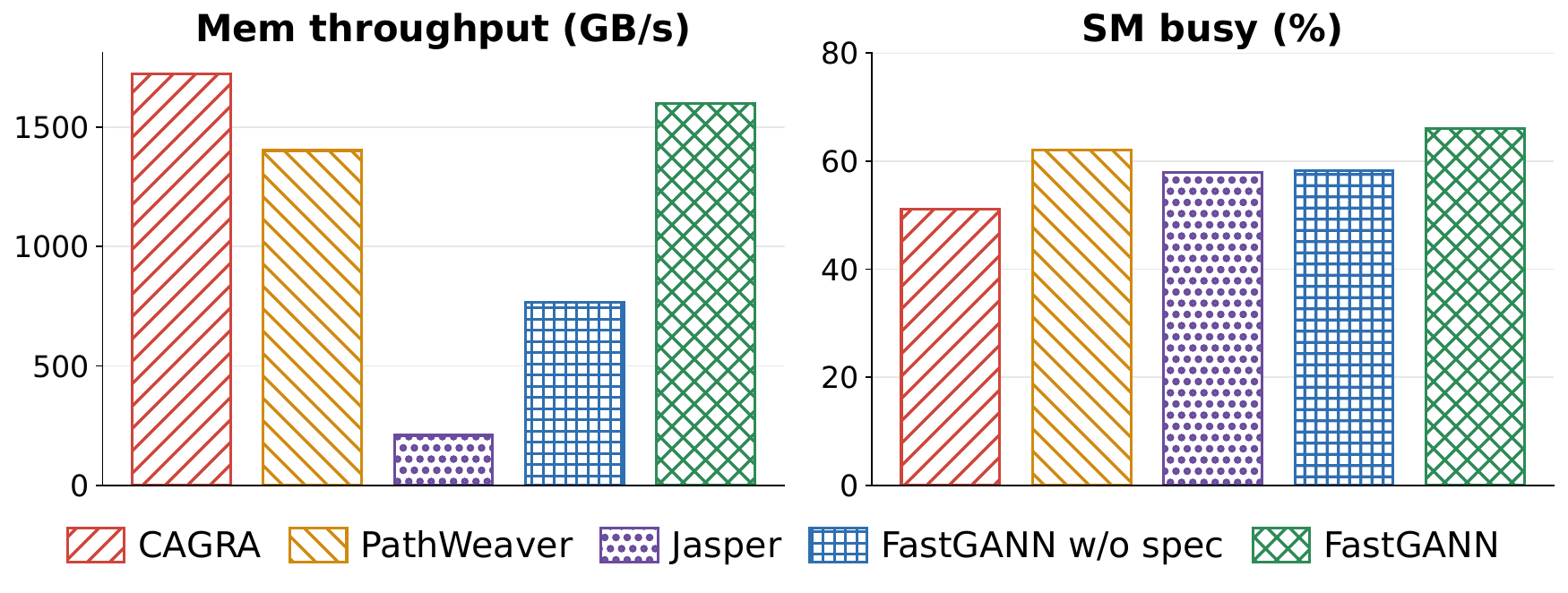}
    \vspace{-13pt}
    \caption{\small H200 GPU utilization for \sift at 95\% recall@100.     }
    \vspace{-11pt}
    \label{fig:hw-util}
    \Description{}
\end{figure}

\cref{fig:hw-util} shows GPU hardware utilization, collected from NSight profiler. First, we see that CAGRA is bandwidth-bound. Jasper improves SM utilization over CAGRA, but the DRAM bandwidth is highly underutilized. Also, applying speculation on Jasper (not shown) does not help much, because the convergence is still perturbed by the quantized beam ranking. \sysname w/o spec (i.e., \rprune) already improves memory throughput compared to Jasper. \sysname adds hardware-aware speculation on \rprune, and further boosts it. This is expected as pruning can avoid accessing the raw vectors of those unpromising candidates, and thus more effectively leverage the DRAM bandwidth for loading really useful data. Furthermore, speculation helps better leverage the available bandwidth to simultaneously explore multiple expanders in Phase-2. On the right, we observe that \rprune also improves the SM utilization compared to Jasper (i.e., \rrank), thanks to the better balanced computational work and memory accesses through pruning.

\begin{figure}[b]
    \centering
    \includegraphics[width=0.9\linewidth]{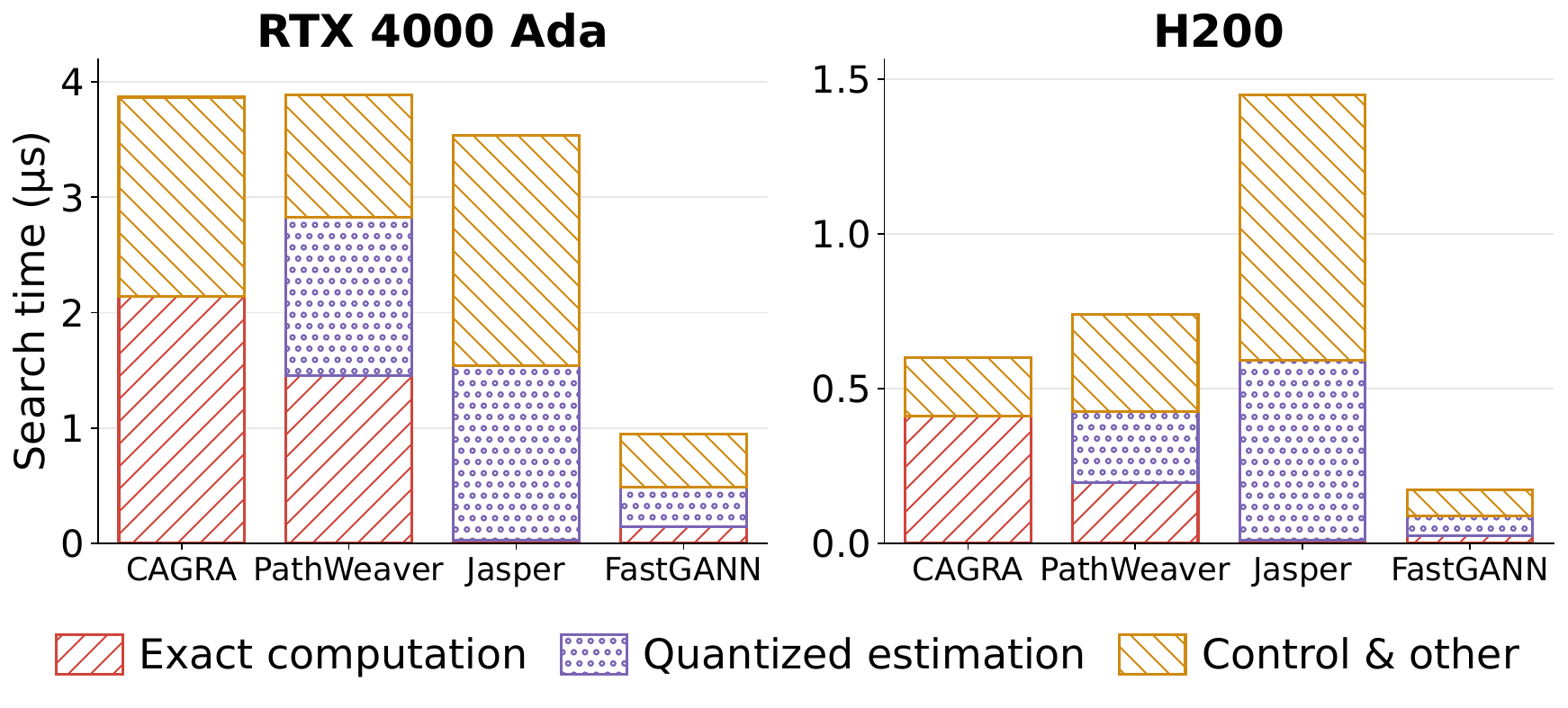}
    \vspace{-12pt}
    \caption{\small GPU search time breakdown over \sift at 95\% recall@100.}
    \vspace{-3pt}
    \label{fig:breakdown}
    \Description{}
\end{figure}

Note that PathWeaver shows both high memory and compute throughput. Due to the poor estimation of its sign-bit, it has to prune very conservatively to achieve high recall, which requires lots of raw vector loading, and is eventually similar to CAGRA.

\begin{figure*}[t]
    \centering
    \begin{subfigure}{0.31\linewidth}
        \centering
        \includegraphics[width=\linewidth]{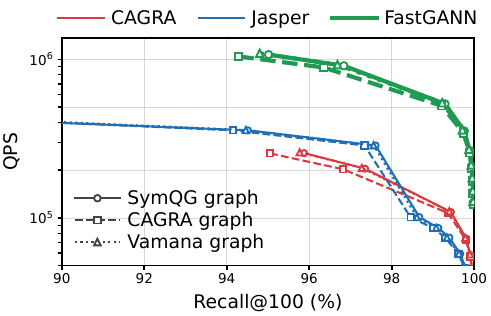}
        \vspace{-16pt}
        \caption{\small Varying graph structures for \sift, $\Delta$=32.}
        \label{fig:sensitivity_graph_structure}
    \end{subfigure}
    \hfill
    \begin{subfigure}{0.31\linewidth}
        \centering
        \includegraphics[width=\linewidth]{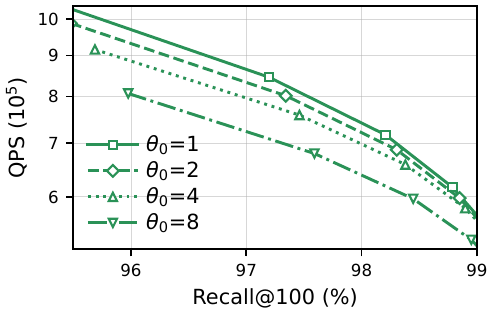}
        \vspace{-16pt}
        \caption{\small Phase-1 speculation degree $\theta_0$ on {\sift}.}
        \label{fig:sensitivity_phase1_spec}
    \end{subfigure}
    \hfill
    \begin{subfigure}{0.31\linewidth}
        \centering
        \includegraphics[width=\linewidth]{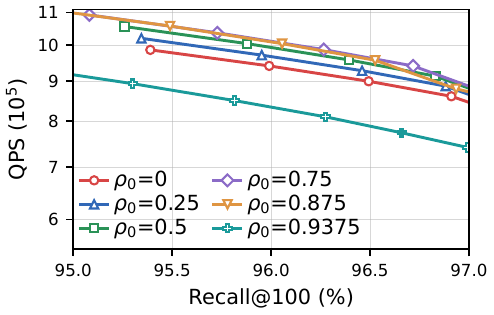}
        \vspace{-16pt}
        \caption{\small Varying $\rho_0$ on \sift.}
        \label{fig:sensitivity_phase1_rho}
    \end{subfigure}
    \vspace{-12pt}
    \caption{\small Sensitivity studies by varying (a) graph structures; (b) initial speculation degree $\theta_0$; and (c) initial pruning ratio $\rho_0$.}
    \vspace{-9pt}
    \label{fig:sensitivity}
\end{figure*}

\cref{fig:breakdown} shows the search time breakdown on RTX4K and H200. We split the execution time into three parts: exact distance computation, quantized distance computation, and control/other (e.g., beam management). On both GPUs, PathWeaver is slower than CAGRA because it saves limited exact-distance work and yields extra estimation cost or more control overhead. Jasper almost eliminates all exact-distance work, but the estimation cost is non-trivial due to more iterations, and control cost is high as discussed in \cref{subsect:end2end}. 


\noindent
{
{\bf Sensitivity to quantizers}. \cref{tab:quantizers} shows \sysname performance using different quantizers, RaBitQ and TurboQuant (MSE version), with various bits. We find that 4-bit RaBitQ performs the best across all configurations. TurboQuant performs equally to RaBitQ at 6-bit, but it is worse than RaBitQ when using fewer bits. We find that TurboQuant is unable to match RaBitQ’s accuracy at the same bit-width (2-bit or 4-bit), and this is more noticeable at 2-bit where accuracy is the most vulnerable. The accuracy difference between RaBitQ and TurboQuant has also been confirmed in prior work~\cite{RevisitRaBitQ}: to meet an error bound with confidence $1-\delta$, the number of bits $N_b$ must grow with 1/$\delta$; RaBitQ is proven to have $\log\log(1/\delta)$, while TurboQuant has $\log(1/\delta)$, exponentially worse than RaBitQ.  
}



\begin{table}[t]
\centering
\caption{\small Quantizer sensitivity of \sysname{} on RTX4000 Ada: QPS speedup over baselines at 95\% recall@100 on \sift, $\Delta$=32. Jasper uses per-node 4-bit RaBitQ; PathW uses per-edge single sign-bit. }
\vspace{-9pt}
\label{tab:quantizers}
\small
\setlength{\tabcolsep}{5pt}
\begin{tabular}{lrrrrrr}

\toprule
 & \multicolumn{3}{c}{RaBitQ} & \multicolumn{3}{c}{TurboQuant} \\
\cmidrule(lr){2-4}\cmidrule(lr){5-7}
 & 2-bit & 4-bit & 6-bit & 2-bit & 4-bit & 6-bit \\
\midrule
vs.\ CAGRA      & 2.75$\times$ & 4.13$\times$ & 3.63$\times$ & 1.20$\times$ & 2.98$\times$ & 3.56$\times$ \\
vs.\ PathWeaver & {2.62$\times$} & {3.95$\times$} & {3.47$\times$} & {1.14$\times$} & {2.85$\times$} & {3.40$\times$} \\
vs.\ Jasper     & 2.07$\times$ & 3.11$\times$ & 2.74$\times$ & 0.90$\times$ & 2.25$\times$ & 2.68$\times$ \\
\midrule
Codebook (GiB)  & 0.04 & 0.07 & 0.10 & 0.04 & 0.07 & 0.10 \\
\bottomrule
\end{tabular}
\vspace{-6pt}
\end{table} 

\noindent
{\bf Sensitivity to degree $\Delta$ and recall target $k$}. 
\cref{tab:degree_topk} shows our speedups over baselines under various $\Delta$ and $k$. Compared to CAGRA, \sysname achieves higher speedups on larger $\Delta$ for both $k$=10 and 100, because our hardware-aware pruning+speculation can effectively reduce more work under higher graph degrees. The trend is reversed when compared to Jasper, because low-degree graphs are more vulnerable to estimation error and Jasper's accuracy-work tradeoff is even less efficient. Compared to PathWeaver, we achieve higher speedups for $k$=100, which is the `harder' setting than $k$=10; PathWeaver has to prune more conservatively for $k$=100.

\begin{table}[b]
\centering
\caption{\small Varying graph degree $\Delta$ and top-$k$: geomean QPS speedup of \sysname{} across six 1M datasets {on RTX 4000 Ada} at 95\% recall.}
\vspace{-11pt}
\label{tab:degree_topk}
\small
\begin{tabular}{lrrrrrr}
\toprule
 & \multicolumn{3}{c}{top-10} & \multicolumn{3}{c}{top-100} \\
\cmidrule(lr){2-4} \cmidrule(lr){5-7}
 & $\Delta$=16 & $\Delta$=32 & $\Delta$=64 & $\Delta$=16 & $\Delta$=32 & $\Delta$=64 \\
\midrule
vs. CAGRA  & 3.07$\times$ & 4.98$\times$ & 6.61$\times$ & 3.22$\times$ & 4.68$\times$ & 5.91$\times$ \\
vs.\ PathWeaver & 4.10$\times$ & 3.03$\times$ & 3.53$\times$ & 4.61$\times$ & 3.82$\times$ & 3.40$\times$ \\
vs. Jasper & 7.52$\times$ & 2.74$\times$ & 2.39$\times$ & 13.19$\times$ & 4.24$\times$ & 2.63$\times$ \\
\bottomrule
\end{tabular}
\end{table}

\noindent
\textbf{Sensitivity to Phase-1 speculation $\theta_0$.}
As discussed in ~\cref{subsect:autotune}, speculation in Phase-1 is not beneficial because early search aims to navigate quickly toward the query’s neighborhood, and speculation at this point can delay that transition. We further investigated this pattern in \cref{fig:sensitivity_phase1_spec}, where we explored different $\theta_{0}$ in Phase-1, with $\rho_0$=0.5 fixed. 
We keep the total number of survived candidates per iteration within the candidate buffer's fast-sorting bound. This ensures that the throughput is not impacted by increasing beam-management pressure. Overall, increasing $\theta_{0}$ decreases the overall performance. We observe the same trend for all other tested cases. This confirms that $\theta_{0}$=1 is constantly the best configuration, and no hand tuning is needed for it.

\noindent
\textbf{Sensitivity to initial pruning ratio $\rho_0$.}
In \cref{fig:sensitivity_phase1_rho}, we evaluate the sensitivity to different $\rho_0$ values at the search Phase-1. We observe that the performance is not sensitive to \(\rho_0\) unless it is too aggressive: the curves remain overlapped across a broad range (0.5--0.875) of $\rho_0$ values, with the only exceptions below 0.3 or above 0.9. When $\rho_0$ is set too high, the early-stage pruning would be overly aggressive and start to noticeably hurt the recall-QPS tradeoff. When $\rho_0$ is too low, it increases unnecessary work and slows down the search. This justifies the $\rho$-stepping design in our controller: we pick a safe value, $\rho_0$=0.5, between (0.3, 0.9), and gradually increase it to the bound, which balances the work and accuracy well.

\noindent
\textbf{Sensitivity to query batch size.} On RTX 4000 Ada at 95\% Recall@100, \sysname processes the 10K \sift queries in batches of 1K, 2K, 5K, and 10K, which yields speedups of $3.55\times$, $3.59\times$, $3.68\times$, and $3.72\times$ over CAGRA, respectively.

\section{Related Work} \label{sect:related}

\hlt{GPU graph ANNS}.
Faiss and cuVS/CAGRA~\cite{Faiss,cuVS,CAGRA} optimize graph search around GPU execution. These systems are effective at exposing parallelism, but they largely rely on exact-distance evaluation during search. \sysname is complementary: it keeps exact distances for beam maintenance, where accuracy is critical, but uses quantized estimates to prune candidates before exact evaluation. Thus, our focus is not only GPU mapping, but also deciding where approximation can be safely introduced in GPU graph traversal.

\hlt{Quantized and pruned search}.
SymphonyQG~\cite{SymphonyQG} integrates RaBitQ~\cite{RaBitQ} with graph search on CPUs by using quantized distances to rank the beam. Jasper leverages RaBitQ for beam ranking in GPU ANNS. Our characterization shows that this strategy does not transfer well to GPUs, because approximate beam ordering can slow convergence and increase queue-management work. \sysname instead uses quantized distances only for error-tolerant neighbor pruning, while keeping beam ranking exact. This also differs from PathWeaver~\cite{PathWeaver}, which uses sign-bit pruning scores that weakly correlate with exact distance. Moreover, \sysname couples pruning with speculation to better leverage GPU bandwidth.

\hlt{Parallel and speculative traversal.}
Prior CPU systems exploit parallelism across queries or within a query~\cite{ParlayANN,iQAN}, and speculative execution has been studied for ordered graph problems such as shortest paths~\cite{Swarm,Optimistic,GPU-SSSP,delta-stepping}. In batched GPU ANNS, however, inter-query parallelism already provides substantial bandwidth utilization, so speculation alone can introduce redundant work without improving throughput. \sysname makes speculation effective by coupling it with pruning: pruning reduces work and creates bandwidth slack, while speculation uses this slack to recover parallelism.

\hlt{Early termination \& early-break.}
Early termination reduces work by stopping the search as soon as possible; the key challenge is how to predict whether the target recall has been achieved~\cite{Darth,ProS,LAET,VBASE}. Early-break techniques reduce distance-computation work by stopping a partial distance computation once it is guaranteed not to affect the result~\cite{SkipComputing,ADSampling,PEOs,DDCres,DEDA,ANSMET}. These techniques are orthogonal to \sysname: they reduce when or how much distance work is performed, while \sysname controls where approximation and parallelism are used during graph traversal. Incorporating them into \sysname is an interesting direction for future work.

\noindent
{\bf Scale-out ANNS}.
Multi-GPU~\cite{PathWeaver, cuVS}, 
out-of-core~\cite{BANG, FlowANN, GustANN, Rummy, FusionANNS, SVFusion, AMG} and disk-based solutions~\cite{Starling, SPFresh, FlashANNS, RaBitQ-SSD, PipeANN, OdinANN} also exist to scale out computation beyond GPU memory. Specifically, GustANN~\cite{GustANN} and BANG~\cite{BANG} store PQ codes in the GPU memory which avoids most of the accesses to the raw vectors.
GustANN also overlaps the CPU and GPU work, and thus outperforms BANG.
SVFusion~\cite{SVFusion} uses GPU memory to cache data vectors.  
FlowANN~\cite{FlowANN} decomposes step-level dependencies, exploiting the discovery–expansion window to overlap data transfer with GPU computation.
Many techniques are complementary to \sysname's out-of-core mode, such as SVFusion's caching and GustANN and FlowANN's compute and data transfer overlapping. On the other hand, adopting our GPU search method in the existing multi-GPU and out-of-core systems would also improve their performance.

\section{Conclusion}

This paper presents \sysname, a new GPU graph-ANNS method that adaptively balances accuracy and work. We show that directly porting CPU-style quantized search to GPUs can hurt convergence speed and leave bandwidth underutilized. These results motivate a hybrid-precision design that preserves exact distances for precision-critical beam ranking and expander selection, while using high-correlation quantized estimates only for error-tolerant neighbor pruning. \sysname further employs hardware-aware speculative expansion so that the work saved by pruning is converted into useful GPU parallelism, and uses a bounded phase-adaptive controller to adjust pruning and speculation online. Across diverse datasets, \sysname consistently improves the recall--throughput trade-off over strong GPU baselines, including CAGRA/cuVS, PathWeaver, and Jasper. These results show that high-recall GPU graph search requires co-optimizing accuracy, work efficiency, and hardware parallelism rather than optimizing any one of them in isolation.

\clearpage
\bibliographystyle{ACM-Reference-Format}
\bibliography{refs/ref-ann-algo,refs/ref-ann-sw,refs/ref-ann-hw,refs/ref-ann-disk}

\end{document}